\documentclass[journal]{IEEEtran}
\ifCLASSINFOpdf
\else
\fi
\usepackage{microtype} 
\usepackage{graphicx} 

\usepackage[table,xcdraw,dvipsnames]{xcolor}
\usepackage{url}
\usepackage{cite}
\definecolor{bupt-blue}{rgb}{0,0.2,0.6}
\definecolor{cvpr-blue}{rgb}{0.21,0.49,0.74}
\definecolor{dark-red}{rgb}{0.6,0,0}
\definecolor{thu-purple}{rgb}{0.4,0.031,0.455}
\definecolor{nyu-purple}{rgb}{0.333,0.204,0.533}
\definecolor{harvard-crimson}{rgb}{0.647,0,0.118}
\usepackage[colorlinks=true, linkcolor=dark-red, citecolor=bupt-blue]{hyperref}

\usepackage{enumitem}
\usepackage{wrapfig}
\usepackage{siunitx}

\usepackage{times}
\usepackage{helvet}
\usepackage{courier}

\usepackage{amsmath,amssymb,amsfonts}
\usepackage{bm}
\usepackage{ntheorem}

\newtheorem*{*thm}{Theorem}

\newtheorem*{*lemma}{Lemma}

\def\ie{\mbox{\textit{i.e.}, }}
\def\eg{\mbox{\textit{e.g.}, }}

\def\aka{\mbox{\textit{a.k.a.}, }}

\usepackage{graphicx}
\usepackage{wrapfig}

\usepackage{caption}
\usepackage{booktabs}
\usepackage{array}
\usepackage{tikz-cd}
\usepackage{multirow}
\usepackage{multicol}
\usepackage{colortbl}
\usepackage{makecell}
\usepackage{tabularx}
\usepackage{adjustbox}

\usepackage{pifont}

\definecolor{ratinggood}{RGB}{34,139,34}
\definecolor{ratingmedium}{RGB}{240,170,0}
\definecolor{ratingpoor}{RGB}{192,50,50}

\definecolor{best}{HTML}{0a5a0a}
\definecolor{worse}{HTML}{a01010}

\newcommand{\worse}[1]{\textcolor{worse}{#1}}
\definecolor{better}{HTML}{0a5a0a}

\usepackage[most]{tcolorbox}
\usepackage{etoolbox}

\newcounter{remarkcount}
\newtcolorbox{remark}[1][]{
	enhanced,
	breakable,
	colback=black!1!white,
	colbacktitle=gray!10,
	coltitle=black,
	colframe=gray!10,
	fonttitle=\small\bfseries,
	title={\refstepcounter{remarkcount}Remark~\Roman{remarkcount}\ifstrempty{#1}{}{~(#1)}},
	boxrule=1.0pt,
	arc=3pt,
	left=6pt, right=6pt, top=4pt, bottom=4pt,
	toptitle=2pt, bottomtitle=2pt,
	fontupper=\small,
}

\definecolor{pink}{rgb}{1, 0.753, 0.796}
\definecolor{prim}{rgb}{0.965, 0.914, 0.945}
\definecolor{aquaisland}{rgb}{0.6352, 0.851, 0.8078}
\definecolor{whitelilac}{rgb}{0.945, 0.914, 0.965}
\definecolor{ecruwhite}{rgb}{0.945, 0.965, 0.914}
\definecolor{teal}{rgb}{0, 0.502, 0.502}
\definecolor{sidecar}{rgb}{0.9686, 0.9059, 0.8078}
\definecolor{peachcream}{rgb}{1, 0.9451, 0.8784}
\definecolor{catskillwhite}{rgb}{0.9529, 0.9765, 0.9765}
\definecolor{botticelli}{rgb}{0.8235, 0.9098, 0.9098}
\definecolor{junglemist}{rgb}{0.6824, 0.8314, 0.8314}
\definecolor{neptune}{rgb}{0.5412, 0.7530, 0.7530}
\definecolor{azalea1}{rgb}{0.9686, 0.7922, 0.7883}
\definecolor{azalea2}{rgb}{0.9804, 0.8588, 0.8471}
\definecolor{prelude}{rgb}{0.8235, 0.7059, 0.8706}
\definecolor{lightred}{RGB}{255, 248, 248}
\definecolor{lightblue}{RGB}{245, 250, 255}

\colorlet{colorFst}{Green!25}
\colorlet{colorSnd}{SpringGreen!45}
\colorlet{colorTrd}{Yellow!30}
\colorlet{colorLow}{darkgray!30}
\colorlet{colorDeg}{Orange!30}

\newcolumntype{C}[1]{>{\centering\arraybackslash}p{#1}}
\newcolumntype{L}{>{\raggedright\arraybackslash}X}
\newcolumntype{R}{>{\raggedleft\arraybackslash}X}

\usepackage{algorithm,algpseudocode}

\usepackage{stackengine}
\usepackage{threeparttable}

\newif\ifclean
\cleantrue   
\ifclean
\definecolor{blue}{rgb}{0,0,0}
\fi

\begin{document}

\title{VGTT: Feed-Forward Visual Geometry Token Transmission for 6G Immersive Communication}

\author{Hai-Long~Qin,
	    Jincheng~Dai,~\IEEEmembership{Member,~IEEE},
	    Sixian~Wang,~\IEEEmembership{Member,~IEEE},
	    Guo~Lu,~\IEEEmembership{Member,~IEEE},
	    Lei~Luo,~\IEEEmembership{Member,~IEEE},
	    Ce~Zhu,~\IEEEmembership{Fellow,~IEEE},
	    Wenjun~Zhang,~\IEEEmembership{Fellow,~IEEE},
	    and Ping~Zhang,~\IEEEmembership{Fellow,~IEEE}

\thanks{This work was supported in part by the National Key Research and Development Program of China under Grant 2024YFF0509700, in part by the National Natural Science Foundation of China under Grant 62371063, Grant 62293481, Grant 62471290, Grant 62471294, Grant 62231022, Grant 62321001, in part by the Beijing Municipal Natural Science Foundation under Grant L232047, in part by the Postdoctoral Fellowship Program of China Postdoctoral Science Foundation (CPSF) under Grant GZB20250810, in part by the Fundamental Research Funds for the Central Universities under Grant 2026U40-6, and sponsored by Beijing Nova Program. \textit{(Corresponding author: Jincheng Dai.)}}

\thanks{Hai-Long Qin, Jincheng Dai, and Ping Zhang are with Beijing University of Posts and Telecommunications. Sixian Wang, Guo Lu, and Wenjun Zhang are with Shanghai Jiao Tong University. Lei Luo is with Chongqing University of Posts and Telecommunications. Ce Zhu is with University of Electronic Science and Technology of China.}

\thanks{The public project page is available at: \url{https://qin-jingyun.github.io/VGTT}.}

\vspace{-0.2em}
}

\maketitle
\begin{abstract}
	Synchronizing the 3D physical world with its digital counterparts is a fundamental real-to-sim task of digital twin networks (DTNs), which support real-time and application-aware services for 6G immersive communication. To build such a digital twin, the receiver requires multiple geometric attributes that downstream 3D tasks use together. Existing methods separate the representation and transmission of these attributes: occupancy-unit paradigm sends raw 3D primitives in one specific format such as point clouds, while pixel-feature paradigm sends compressed 2D views without conveying geometry, leaving the receiver to recover it. To address these limitations, we propose Visual Geometry Token Transmission (VGTT), a new paradigm that transmits geometry-aware semantic tokens as a unified representation through cross-view spatial reasoning at the transmitter, and predicts multiple 3D attributes from these tokens at the receiver in a single feed-forward pass. Under bandwidth and channel constraints, VGTT treats geometric semantics and spatial details as two complementary levels and integrates three channel-aware components built upon neural joint source-channel coding to handle bandwidth allocation, channel protection, and feature recovery in an end-to-end manner. Experiments confirm that VGTT achieves a favorable bandwidth-latency-fidelity trade-off while maintaining channel robustness and task versatility. VGTT thus offers a scalable foundation for closed-loop DTNs in 6G immersive communication.
\end{abstract}

\begin{IEEEkeywords}
	6G, immersive communication, digital twin, feed-forward visual geometry, token transmission.
\end{IEEEkeywords}
\section{Introduction}
\label{sec:introduction}

\IEEEPARstart{T}{he} sixth-generation (6G) wireless network, formalized under IMT-2030, identifies immersive communication as one of its primary usage scenarios, in which the wireless edge is required to deliver three-dimensional (3D) information across the physical and digital worlds in real time~\cite{shen2023toward}. Emerging applications such as extended reality (XR), holographic telepresence, embodied robotics, and the industrial metaverse~\cite{xu2023survey} share a common premise: the transmitter and receiver must hold a continuously synchronized 3D understanding of the same scene, rather than exchange a stream of decoupled two-dimensional (2D) observations. Such synchronized understanding is the role envisioned for digital twin networks (DTNs) in next-generation wireless systems~\cite{sheraz2024comprehensive}. Departing from the conventional view that treats digital twins as passive mirrors of wireless infrastructure, recent literature positions DTNs as active agents that span the physical and digital worlds and reconfigure wireless resources in a closed-loop manner\footnote{\emph{Closed-loop} refers to a sensing $\to$ modeling $\to$ decision $\to$ actuation cycle between the physical world and its digital twin, where sensed observations are used to update the twin, whose decisions are subsequently fed back to control or reconfigure the physical system.} for application-aware, mission-critical objectives~\cite{xiang2024realizing, pan2025survey}. Under this view, immersive communication reduces to a representational question at the wireless edge: \emph{what should be transmitted across the channel so that the receiver can sustain a synchronized, application-ready 3D twin of the source scene under stringent communication constraints?}

\begin{figure}[t]
	\centering
	\includegraphics[width=\columnwidth]{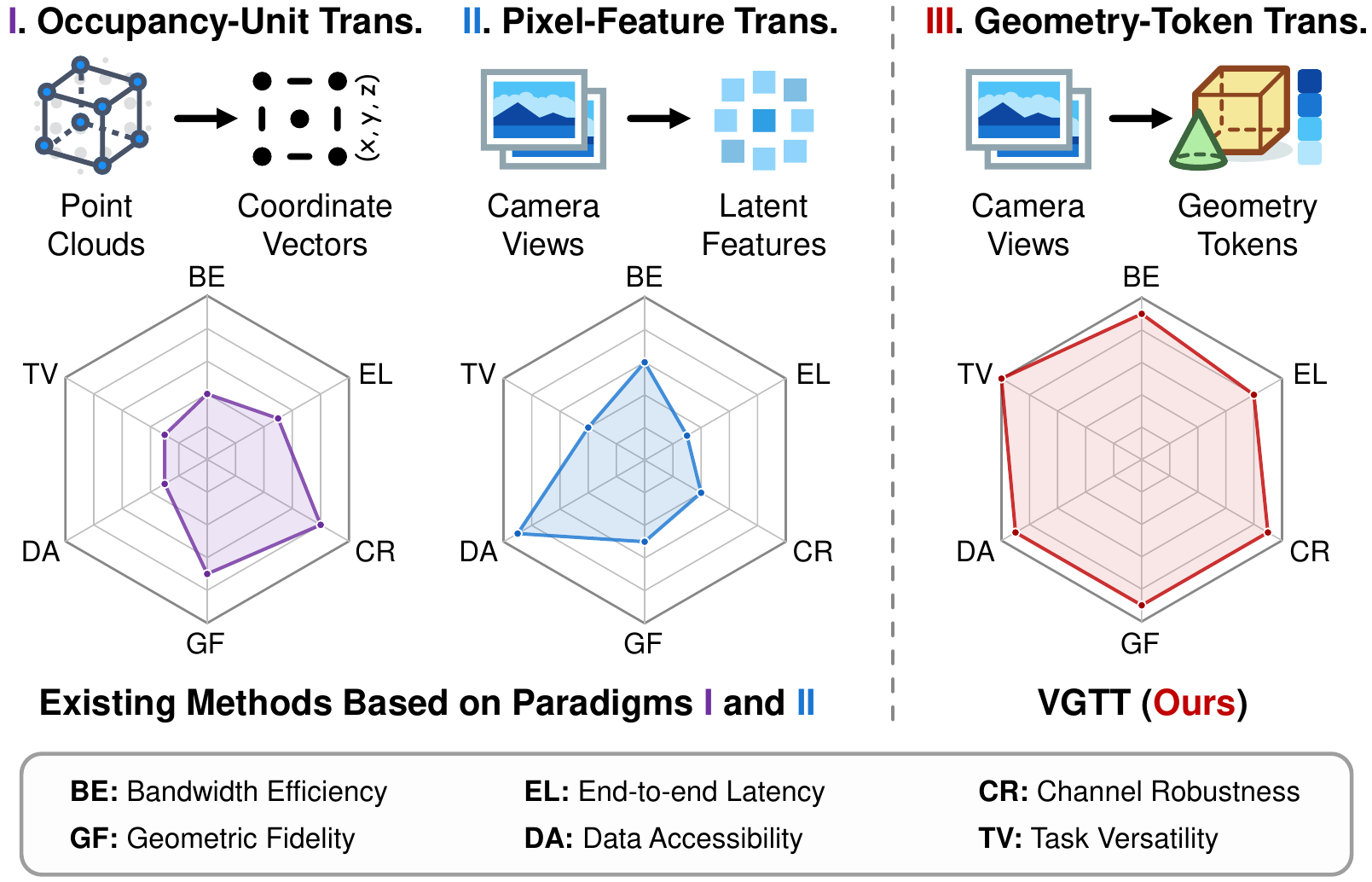}
	\caption{Paradigm shift from transmitting occupancy units or pixel features to transmitting geometry tokens for 6G immersive communication. The radar charts compare the three paradigms across six dimensions, where a larger enclosed area indicates more favorable overall performance, {\color{blue}showing qualitative relative rankings supported by experiments.} Unlike occupancy-unit transmission (\textcolor[HTML]{660874}{Paradigm~I}) and pixel-feature transmission (\textcolor[HTML]{003399}{Paradigm~II}), the proposed VGTT (\textcolor[HTML]{8B0012}{Paradigm~III}) performs cross-view spatial reasoning at the transmitter and conveys compact geometry tokens through the channel in a single feed-forward pass, advanced across all considered dimensions.}
	\label{fig:para}
\end{figure}

The difficulty of this question lies in three core requirements that immersive communication demands, namely bandwidth efficiency, ultra-low end-to-end latency, and geometric fidelity, all of which the conventional 3D delivery pipelines treat as competing rather than co-designed. The wireless setting further introduces channel robustness, while the closed-loop DTNs add task versatility. Existing 3D wireless transmission designs fall into two paradigms distinguished by the form of the transmitted object, as shown in Figure~\ref{fig:para}. \textbf{The first paradigm}, \emph{occupancy-unit transmission}, sends raw 3D primitives such as point clouds, voxels, or meshes through the channel~\cite{bian2024wireless, wu2024semantic}; the payload is committed to one specific 3D format, and scales with spatial resolution, acquiring such primitives at the source requires dedicated 3D sensors that limit deployability at the transmitter, and the resulting payload cannot be shared across multiple downstream 3D tasks~\cite{shao2025point, zhang2025deep, lyu2025pcst, yang2026channel}. \textbf{The second paradigm}, \emph{pixel-feature transmission}, sends compressed multi-view images without conveying geometry, and leaves the entire 2D-to-3D recovery to the receiver, which must then run an additional multi-view stereo step, typically iterative per-scene optimization, thus inflating latency, amplifying pixel-level distortion into the recovered geometry, and pushing heavy reconstruction load onto resource-constrained edge devices~\cite{peng2025large, gong2025live}. Both paradigms thus separate the representation of geometric attributes from their wireless transmission: occupancy-unit schemes commit the representation to one specific 3D format before transmission, while pixel-feature schemes commit the transmission to 2D views before any geometric representation is formed. \emph{Neither paradigm jointly shapes the representation and transmission of geometry}, so all these requirements cannot be advanced jointly. This motivates the central question of our work: \emph{can a 3D wireless transmission paradigm be established that simultaneously delivers bandwidth efficiency, low latency, and geometric fidelity, while remaining robust under adverse channel conditions and scalable across diverse downstream immersive tasks?}

Two recent advances from adjacent fields now suggest a way out. On the representation side, feed-forward\footnote{\emph{Feed-forward} refers to a single-pass inference mode in which the neural network produces a complete 3D prediction without iterative per-scene optimization. This property is essential to transmission, since the transmitter must produce the channel payload within a strict latency budget.} multi-view stereo, exemplified by Visual Geometry Grounded Transformer (VGGT)~\cite{wang2025vggt}, has shown that one transformer pass over unposed multi-view images suffices to predict depth maps, point clouds, and camera parameters at scene-agnostic, real-time speed, removing the per-scene optimization characteristic of Structure-from-Motion (SfM)~\cite{schonberger2016structure} and providing the expected geometric representation that the wireless channel should carry. On the transmission side, semantic communication has shown that deep learning-based joint source-channel coding (JSCC), once trained end-to-end, can convey task-relevant meaning rather than send every source bit, and yields channel-adaptive semantic representations that degrade gracefully under severe noise and fading~\cite{gunduz2024joint}, providing the mechanism by which such a geometric representation can be jointly optimized with its wireless delivery. Building on this complementarity, we propose \emph{Visual Geometry Token Transmission} (VGTT), \textbf{a third paradigm} {\color{blue}of wireless 3D delivery} that shifts the transmitted object from 3D primitives or 2D views to unified \emph{geometry-aware semantic tokens} distilled through cross-view spatial reasoning at the transmitter, as also depicted in Figure~\ref{fig:para}. Such tokens carry rich geometric information needed by broad downstream 3D tasks, from which lightweight prediction heads at the receiver produce multiple useful 3D attributes.

To make the proposed paradigm work efficiently and robustly under practically constrained wireless channels, we examine how the geometric prediction heads of VGGT consume the backbone features, and find that the four intermediate features required by these heads naturally fall into two groups: high-level layers featuring geometric semantics, and low-level layers featuring spatial details. VGTT therefore transmits one anchor from each group through the channel and recovers the other two intermediate features at the receiver. Since the two anchors differ in their sensitivity to channel impairments and in their compressibility, VGTT must answer three coupled questions: \emph{how to allocate the channel bandwidth between the two anchors, how to protect each anchor against channel corruption according to its sensitivity, and how to recover the two non-transmitted features at the receiver without extra transmission.} These three questions are addressed by three channel-aware components: the \emph{Layer-Adaptive Rate Allocator} (LARA) decides how the channel bandwidth is split between the two anchors; the \emph{Dual-Level Channel Modulator} (DLCM)\footnote{The receiver side employs a structurally symmetric counterpart of DLCM, denoted as Dual-Level Channel Demodulation (DLCD). For brevity, subsequent references to DLCM implicitly include DLCD unless otherwise specified.} gives stronger protection to the more vulnerable anchor whose camera token carries no spatial redundancy; and the \emph{Cross-Layer Inverse Solver} (CLIS) recovers the non-transmitted intermediate features so that the receiver-side prediction heads still receive the multi-scale features required for accurate geometry prediction. The three components are jointly trained through a two-stage procedure consisting of a channel-aware self-distillation stage followed by an end-to-end geometry-forcing stage, so that bandwidth allocation, channel protection, and feature recovery co-adapt across channel conditions rather than being tuned in isolation. The JSCC codec around them is deliberately asymmetric: each anchor has its own encoder at the transmitter, while the receiver shares one decoder body with two layer-specific heads, keeping the transmitter specialized to the two distinct anchors and the receiver light in parameters.

Our contributions are summarized as follows.
\begin{itemize}
	\item We propose VGTT as a novel 3D wireless transmission paradigm that, for the first time, transmits geometry-aware semantic tokens as a unified representation, distilled at the transmitter through cross-view spatial reasoning and used at the receiver to predict multiple 3D attributes in a single feed-forward pass, providing a representation and transmission foundation aligned with the application-aware, closed-loop operation of DTNs in 6G immersive communication.
	\item We design VGTT as an end-to-end differentiable pipeline organized around one key insight, that geometric semantics and spatial details should be transmitted as two complementary levels. To realize this, VGTT integrates three channel-aware components, LARA, DLCM, and CLIS, that co-adapt bandwidth allocation, channel protection, and intermediate-feature recovery, supported by an asymmetric JSCC codec. Experiments confirm that VGTT achieves a favorable bandwidth-latency-fidelity trade-off while maintaining channel robustness and task versatility.
\end{itemize}
\section{Related Work} \label{sec:related}

\subsection{Learning-Based Multi-View Stereo} \label{subsec:re-mvs}
Wireless 3D delivery begins with modeling a geometric representation of the scene. Recent advances in multi-view stereo (MVS) have made this representation increasingly usable. MVS reconstructs dense 3D geometry of a scene from a set of images captured at different viewpoints, and has long served as the cornerstone of image-based 3D reconstruction. Classical pipelines such as COLMAP~\cite{schonberger2016structure} run Structure-from-Motion (SfM) to recover camera parameters, then perform per-view depth estimation and fusion. With the rise of deep learning, learning-based MVS methods have surpassed these pipelines on standard benchmarks~\cite{wang2026learning} but still rely on SfM-calibrated cameras, and are typically grouped by their geometric representation: \textit{depth map-based methods} build a plane-sweep cost volume and regress per-view depth before fusion; \textit{voxel-based methods} regress volumetric signed distance fields but are limited to small scenes by memory cost; and \textit{NeRF-} and \textit{3DGS-based methods}~\cite{mildenhall2020nerf, kerbl20233d} repurpose radiance fields or Gaussian primitives for surface extraction at the cost of per-scene optimization with dense views.

More recent \textit{large feed-forward methods}~\cite{wang2024dust3r, leroy2024grounding, wang2025vggt} replace this explicit pipeline from classical MVS by learning 3D geometry directly from multiple views, jointly regressing various geometric attributes such as camera intrinsics, extrinsics, and dense point maps in a single forward pass. DUSt3R~\cite{wang2024dust3r} pioneers this paradigm by predicting aligned point maps from uncalibrated image pairs, and MASt3R~\cite{leroy2024grounding} adds local feature matching for stronger correspondences; both rely on heuristic global alignment and scale poorly beyond two views. Building on this paradigm, VGGT~\cite{wang2025vggt} removes this limitation by jointly predicting cameras, depth, point maps, and 3D tracks from up to hundreds of views in a single forward pass, often matching optimization-based methods without any bundle adjustment. Follow-up works relax the reference-view assumption~\cite{wang2025pi}, extend to streaming video~\cite{deng2025vggt}, and unify broader geometric tasks under one transformer~\cite{keetha2025mapanything}. This makes the transmitter capable of producing a compact and task-ready geometric representation in real time, but delivering it reliably over wireless channels depends on the transmission side, where semantic communication has progressed in parallel.

\subsection{Semantic-Aware Immersive Communication} \label{subsec:re-trans}
Semantic-aware immersive communication addresses this transmission side, where deep learning-based joint source-channel coding (JSCC) is trained end-to-end to convey task-relevant meaning rather than raw bits~\cite{gunduz2024joint,zhou2026optimization}. Existing schemes converge on two paradigms distinguished by the form of the transmitted object, each instantiated through both separate source-channel coding (SSCC) and JSCC realizations.

\emph{Occupancy-unit transmission} conveys explicit 3D primitives such as point clouds, voxels, or meshes. SSCC-based methods cascade a 3D compression codec, MPEG G-PCC/V-PCC~\cite{graziosi2020overview} or deep point cloud compression~\cite{ma2026deep}, with a separate channel code~\cite{bian2024wireless,shao2025point}. JSCC-based instances such as PCST~\cite{zhang2025deep, lyu2025pcst} merge the two stages into a single end-to-end pipeline, while GenSeC-PC~\cite{yang2026channel} pairs a cross-modal semantic encoder with a diffusion-based decoder for fully analog transmission.

\emph{Pixel-feature transmission} conveys compressed multi-view images and defers geometric recovery to the receiver. SSCC-based instances cascade image and video codecs (\eg JPEG, BPG, HEVC, VVC)~\cite{vzadnik2022image} with classical channel codes, while JSCC-based methods build upon mature deep JSCC backbones~\cite{bourtsoulatze2019deep,yang2024swinjscc}. Toward semantic encoding, GAM-3DSC~\cite{peng2025large} utilizes SAM~\cite{kirillov2023segment} and NeRF~\cite{mildenhall2020nerf} for goal-oriented compression, and LiFiSCvv~\cite{gong2025live} reconstructs volumetric video through a cross-modal VQ-VAE-style~\cite{van2017neural} codec.

Both paradigms, however, separate the representation of geometric attributes from their wireless transmission: occupancy-unit schemes commit the representation to one specific 3D format before transmission, while pixel-feature schemes commit the transmission to 2D views before any geometric representation is formed. Neither paradigm jointly shapes the representation and transmission of geometry. These limitations motivate VGTT, detailed in Section~\ref{sec:method}.
\section{Methodology} \label{sec:method}

\begin{figure*}[t]
	\centering
	\includegraphics[width=0.95\textwidth]{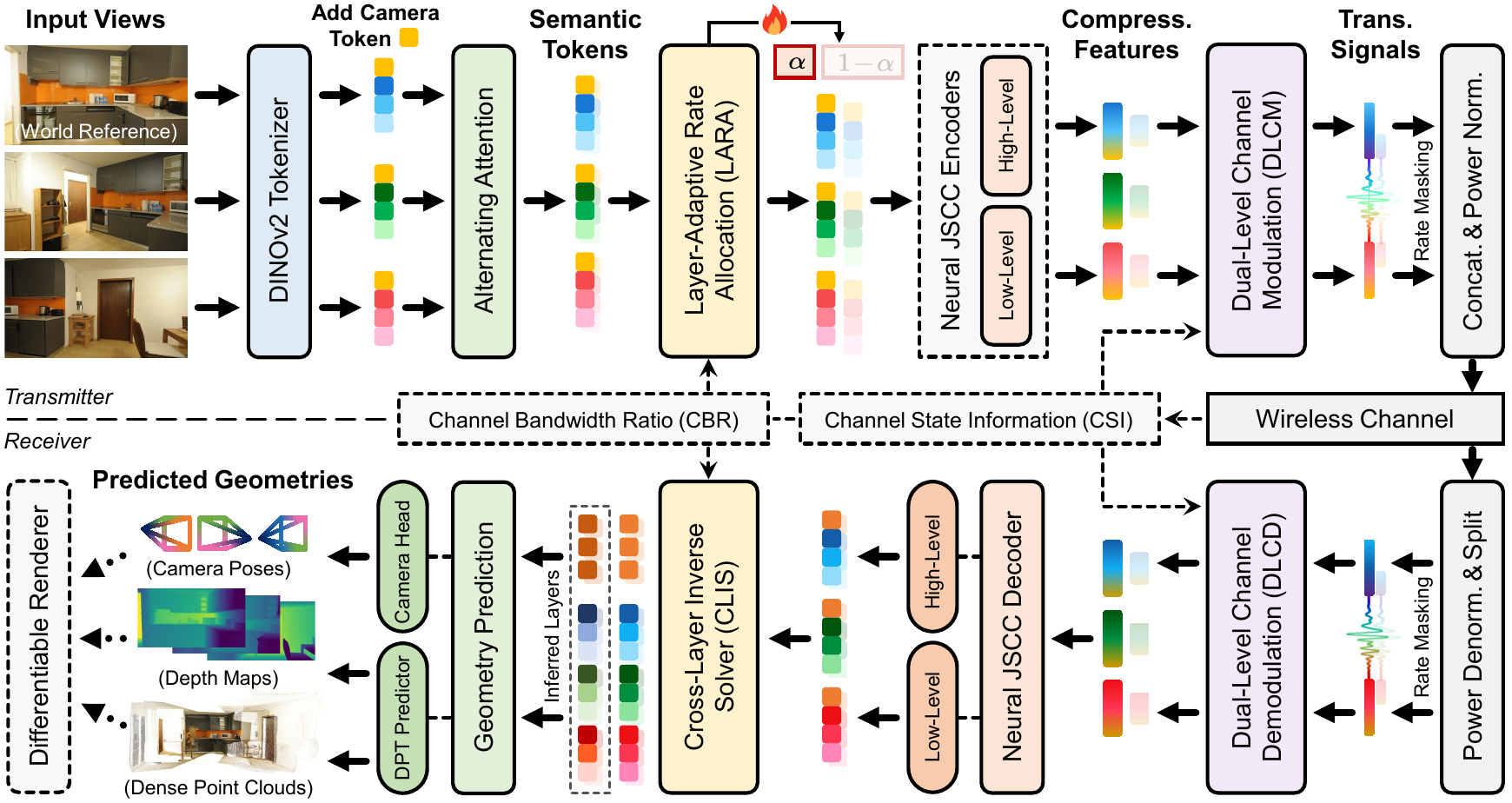}
	\caption{Overall architecture of proposed VGTT. The transmitter extracts geometry-aware semantic tokens from unposed multi-view images through a DINOv2 tokenizer and an Alternating-Attention backbone, then routes the selected anchors through LARA, JSCC encoders, and DLCM before they enter the wireless channel. The receiver mirrors the operations and adds CLIS to infer the non-transmitted intermediate-layer tokens, supplying the multi-scale features required by the DPT head for geometry prediction. Optional downstream modules such as a 3DGS~\cite{kerbl20233d} renderer can be employed on top.}
	\label{fig:arch}
\end{figure*}

\subsection{Preliminaries of VGGT} \label{subsec:mtd-vggt}
VGGT~\cite{wang2025vggt} is a feed-forward transformer that ingests an unposed multi-view image set $\mathcal{I} = \{\mathbf{I}_s\}_{s=1}^{S}$, $\mathbf{I}_s \in \mathbb{R}^{3 \times H \times W}$, and produces, in a single forward pass, a complete 3D state of the underlying scene comprising per-frame camera parameters, depth maps, and dense point maps. The first input view $\mathbf{I}_1$ is taken as the world reference frame, and all 3D quantities are expressed in its coordinate system. We summarize below the three components of VGGT relevant to our design.

\textbf{Patch tokenization.} Each input view $\mathbf{I}_s$ is first passed through a frozen DINOv2 patch tokenizer~\cite{oquab2023dinov2}, denoted as $\mathcal{T}$, which splits the view into a grid of non-overlapping $p \times p$ patches with $p=14$ and embeds each patch into a token of dimension $C = 1024$. This produces $K = (H/p)(W/p)$ patch tokens per view. VGGT additionally appends one learnable camera token and four learnable register tokens~\cite{darcet2024vision} per view\footnote{Register tokens are latent tokens introduced to facilitate global information aggregation and intermediate feature storage during transformer processing.}, so that each view carries $P = 5 + K$ tokens in total and the tokenizer output across all views is a tensor of shape $S \times P \times C$. For the first view, the camera and register tokens are drawn from a dedicated learnable set distinct from those used for the remaining views, which marks $\mathbf{I}_1$ as the world reference frame and lets all 3D predictions adopt its coordinate system.

\textbf{Alternating-Attention backbone.} VGGT processes the tokenizer output via a stack of $L = 24$ Alternating-Attention (AA) blocks, indexed by $l = 0, 1, \ldots, L-1$. Each AA block alternates between two self-attention operators: frame-wise self-attention attends only to tokens within the same view to consolidate spatial context per image, while global self-attention attends jointly across all tokens of all views to exchange information across viewpoints. Stacking the two operators alternately allows every block to contribute to cross-view spatial reasoning without explicit cross-attention layers. We denote the output of the $l$-th AA block as
\begin{equation}
	\mathbf{z}_l \in \mathbb{R}^{S \times P \times 2C}, \qquad l = 0, 1, \ldots, L-1,
\end{equation}
which preserves the token shape across layers.

\textbf{Prediction heads.} Two prediction heads, jointly denoted as $\mathcal{G}$, read the AA features and produce the 3D outputs. The \emph{Camera Head} reads only the deepest layer $\mathbf{z}_{L-1} = \mathbf{z}_{23}$, takes the camera token of each view, and regresses a per-view 9-dimensional camera-pose vector that concatenates a rotation quaternion, a translation vector, and a field-of-view vector. The \emph{DPT Head}~\cite{ranftl2021vision} reads a fixed subset of four AA layers, $\{\mathbf{z}_{4}, \mathbf{z}_{11}, \mathbf{z}_{17}, \mathbf{z}_{23}\}$, takes the patch tokens of each view, and fuses them through a multi-scale assembly into a dense feature map, from which it predicts a per-view depth map and a per-view point map together with their aleatoric confidences. The same multi-scale assembly drives both dense outputs, which is why all four layers are needed at the receiver in our design.

\textbf{Implications for VGTT.} VGGT supplies VGTT with both the building blocks and the design constraints. The DINOv2 tokenizer $\mathcal{T}$ is inherited as is, so VGTT relies on the same patch-level appearance features as VGGT. The AA backbone is reused at the transmitter as a cross-view geometric encoder, so that the features placed on the wireless channel already carry cross-view spatial reasoning and remain compatible with the pretrained prediction heads. Specifically, the four-layer dependency of the DPT Head sets an \emph{effectiveness constraint} of VGTT: any transmission scheme must allow the receiver to deliver features at all four layers to the head, even though channel bandwidth precludes transmitting four full layers. The Camera Head is likewise reused, and its dependence on a single camera token at the deepest layer adds a complementary \emph{reliability constraint}, since this token has no spatial redundancy to absorb channel impairments. The remaining subsections describe how these effectiveness and reliability constraints jointly shape the channel-aware design of VGTT.

\subsection{The Overall Architecture of VGTT} \label{subsec:mtd-arch}
Building on the VGGT preliminaries above, VGTT places a compact selection of AA features on the wireless channel and reconstructs the rest at the receiver, so that geometry prediction proceeds in a single feed-forward pass. The overall pipeline is shown in Figure~\ref{fig:arch}. We first walk through the signal flow, then briefly describe the asymmetric JSCC codec and the three channel-aware modules, and finally outline the training procedure that ties them together.

\textbf{Signal flow.} Given an unposed multi-view image set $\mathcal{I}$, the transmitter first applies the inherited VGGT front end, namely the DINOv2 tokenizer $\mathcal{T}$ followed by the 24-layer AA backbone, to produce the intermediate feature sequence $\{\mathbf{z}_l\}_{l=0}^{L-1}$ introduced in Section~\ref{subsec:mtd-vggt}. Among these, two layers, the deep anchor $\mathbf{z}_{23}$ and the shallow anchor $\mathbf{z}_{11}$, are selected as the only features placed on the channel; the rationale is detailed in Section~\ref{subsec:mtd-lara}. The Layer-Adaptive Rate Allocator (LARA) takes the instantaneous channel state, namely the signal-to-noise ratio (SNR) $\gamma$ and the target channel bandwidth ratio (CBR) $\rho$, and decides how the total channel budget is split between the two anchors, which are then compressed in parallel by a pair of neural JSCC encoders $\mathcal{E}_{23}$ and $\mathcal{E}_{11}$, namely
\begin{equation}
	\mathbf{y}_{23} = \mathcal{E}_{23}(\mathbf{z}_{23}), \qquad \mathbf{y}_{11} = \mathcal{E}_{11}(\mathbf{z}_{11}),
\end{equation}
where $\mathbf{y}_{23}, \mathbf{y}_{11} \in \mathbb{R}^{S \times P \times D}$ live in a common bottleneck of dimension $D = 512$ empirically. The Dual-Level Channel Modulator (DLCM) applies an SNR-aware gating to each compressed anchor in its own path. The two modulated streams are then rate-masked to the per-anchor budgets decided by LARA, concatenated, and jointly power-normalized to produce the channel inputs $\mathbf{s}_{23}, \mathbf{s}_{11}$. The wireless channel $\mathcal{W}$, modeled as a non-trainable stochastic layer that injects additive noise determined by $\gamma$, yields the received counterparts $\hat{\mathbf{s}}_{23}, \hat{\mathbf{s}}_{11}$. Gradients are passed through $\mathcal{W}$ by the straight-through identity to keep the end-to-end pipeline differentiable~\cite{bourtsoulatze2019deep}.

At the receiver, the two streams are denormalized, re-masked, and routed through the symmetric Dual-Level Channel Demodulator (DLCD), which inverts the SNR-aware gating of DLCM. The neural JSCC decoder $\mathcal{D}$ then expands the demodulated streams back to the AA feature dimension $2C$, producing the recovered anchors $\hat{\mathbf{z}}_{23}$ and $\hat{\mathbf{z}}_{11}$. The Cross-Layer Inverse Solver (CLIS) reconstructs the two non-transmitted layers, namely $\hat{\mathbf{z}}_{17}$ from $\hat{\mathbf{z}}_{23}$ and $\hat{\mathbf{z}}_{4}$ from $\hat{\mathbf{z}}_{11}$, so that $\mathcal{G}$ receives the complete four-layer set $\{\hat{\mathbf{z}}_4, \hat{\mathbf{z}}_{11}, \hat{\mathbf{z}}_{17}, \hat{\mathbf{z}}_{23}\}$ at the depths required by the DPT Head. The Camera Head reads the camera token of $\hat{\mathbf{z}}_{23}$ to regress per-view pose vectors, and the DPT Head fuses the four recovered layers to predict per-view depth and point maps together with their confidences. The full set of 3D outputs is thus produced from one compact transmitted payload in a single feed-forward pass.

\begin{figure}[t]
	\centering
	\includegraphics[width=\columnwidth]{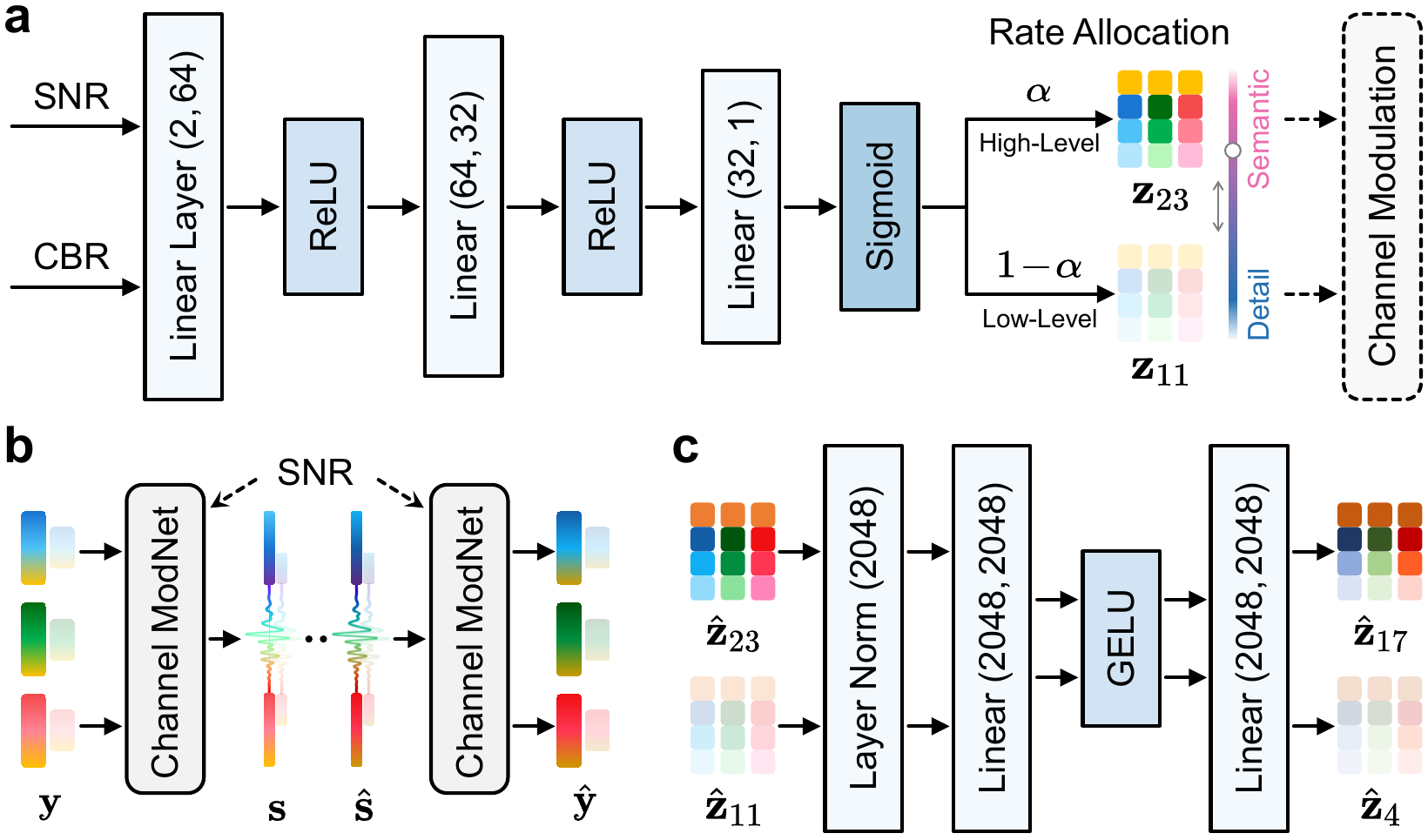}
	\caption{Proposed modules in VGTT. \textbf{(a)} LARA adaptively splits the channel budget between the high-level ($\mathbf{z}_{23}$) and low-level ($\mathbf{z}_{11}$) anchors via a scalar ratio $\alpha$ conditioned on the instantaneous SNR and CBR; \textbf{(b)} DLCM, instantiated with the Channel ModNet of~\cite{yang2024swinjscc}, performs SNR-aware modulation independently on each of the two feature levels; \textbf{(c)} CLIS reverse-infers the unsent intermediate-layer tokens ($\hat{\mathbf{z}}_{4}, \hat{\mathbf{z}}_{17}$) from those recovered ($\hat{\mathbf{z}}_{11}, \hat{\mathbf{z}}_{23}$) by the JSCC decoder.}
	\label{fig:module}
\end{figure}

\textbf{Asymmetric neural JSCC codec.} The codec around the channel is built on transformer blocks and is deliberately asymmetric. At the transmitter, two independent encoders $\mathcal{E}_{23}$ and $\mathcal{E}_{11}$ process the two anchors in parallel, each specializing to the statistics of its own anchor since deep and shallow AA features differ substantially in dynamic range and in how their information is spread across the feature dimension. At the receiver, a single decoder $\mathcal{D}$ shares one transformer body across the two recovered streams and uses two layer-specific linear heads to project each stream back from $D$ to $2C$:
\begin{equation}
	\hat{\mathbf{z}}_{23} = \mathcal{D}_{23}\bigl(\hat{\mathbf{y}}_{23}\bigr), \qquad \hat{\mathbf{z}}_{11} = \mathcal{D}_{11}\bigl(\hat{\mathbf{y}}_{11}\bigr).
\end{equation}

Reusing the decoder body keeps receiver-side parameters light, which matters in immersive scenarios where the receiver may run on resource-constrained edge devices~\cite{xiang2024realizing}.

\textbf{Three channel-aware components.} As illustrated in Figure~\ref{fig:module}, three modules close the signal flow above. LARA (Section~\ref{subsec:mtd-lara}) decides how the channel budget is dynamically split between the two anchors in response to $\gamma$ and $\rho$. DLCM (Section~\ref{subsec:mtd-dlcm}) protects each anchor against channel noise with an independent per-anchor modulation path, paired with a symmetric DLCD at the receiver. CLIS (Section~\ref{subsec:mtd-clis}) reconstructs the two non-transmitted layers from the recovered anchors so that all four DPT-required layers reach the prediction heads. The three components are jointly optimized end-to-end so that their decisions co-adapt across fine-grained channel conditions.

\begin{figure}[t]
	\centering
	\includegraphics[width=\columnwidth]{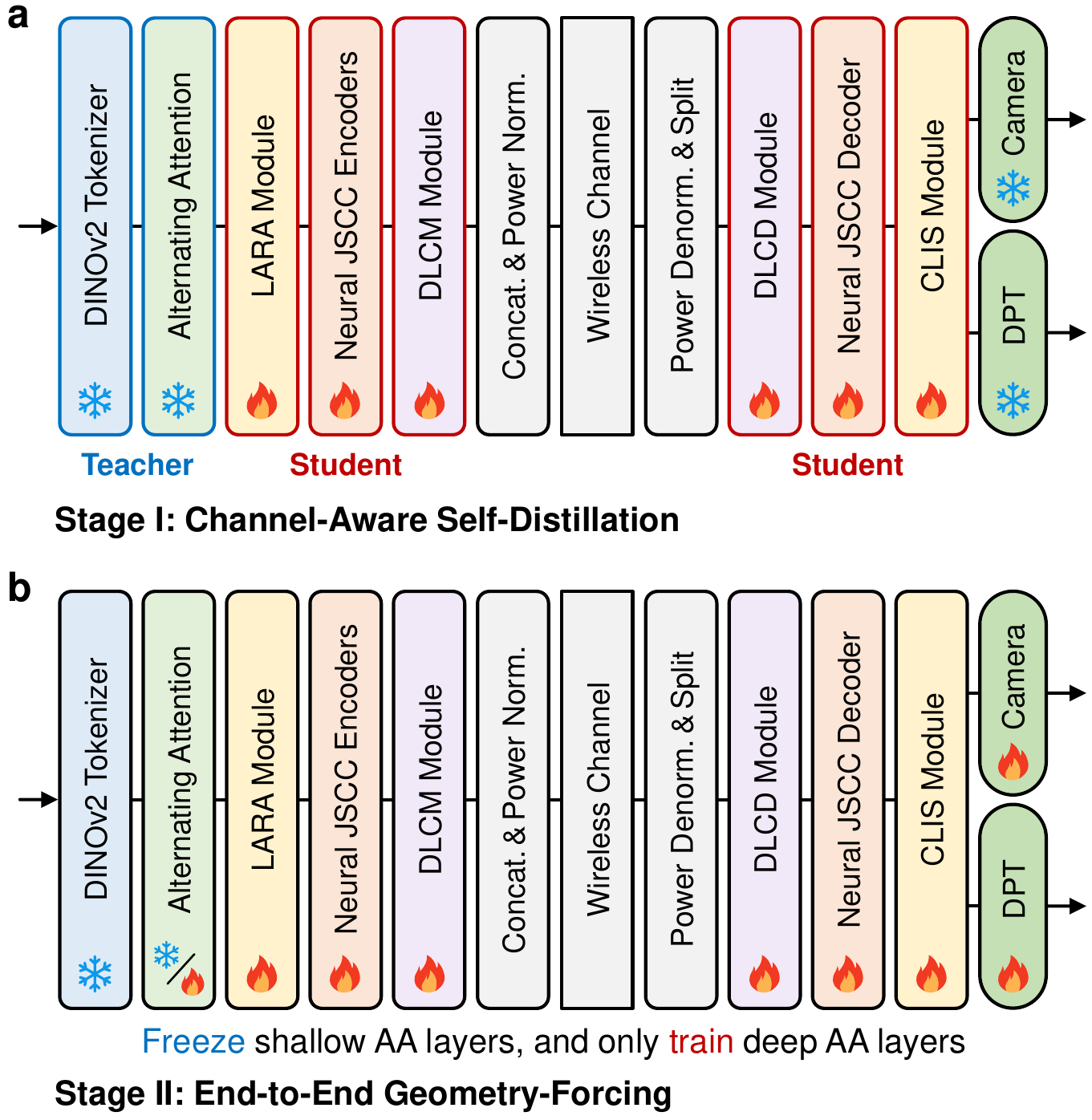}
	\caption{Two-stage training strategy of VGTT. \textbf{(a)} \emph{Stage~I, Channel-aware Self-Distillation}: the DINOv2 tokenizer and the AA backbone act as a frozen teacher whose clean tokens supervise the student modules to recover the same tokens after wireless transmission. \textbf{(b)} \emph{Stage~II, End-to-end Geometry-Forcing}: the deep AA layers and the prediction heads are unfrozen and jointly trained with the student under the geometry-prediction objective, so that the transmitted tokens carry geometry-discriminative information.}
	\label{fig:train}
\end{figure}

\textbf{Two-stage training.} VGTT is trained over wireless channels in two stages with a teacher-student arrangement, as illustrated in Figure~\ref{fig:train}. Across both stages, the inherited VGGT backbone acts as a teacher that provides clean references, namely the original AA features $\{\mathbf{z}_4, \mathbf{z}_{11}, \mathbf{z}_{17}, \mathbf{z}_{23}\}$ for token-level distillation and the ground-truth geometric outputs for downstream supervision. The student modules, namely LARA, JSCC encoders/decoder, DLCM/DLCD, and CLIS, are trained against the teacher under a single loss form:
\begin{equation} \label{eq:loss}
	\begin{split}
		\mathcal{L} = \,& \lambda_1\bigl(\|\hat{\mathbf{z}}_{23} - \mathbf{z}_{23}\|_2^2 + \|\hat{\mathbf{z}}_{11} - \mathbf{z}_{11}\|_2^2\bigr) \\
		& + \lambda_2\bigl(\|\hat{\mathbf{z}}_{17} - \mathbf{z}_{17}\|_2^2 + \|\hat{\mathbf{z}}_{4} - \mathbf{z}_{4}\|_2^2\bigr) \\
		& + \lambda_3\bigl(\mathcal{L}_{\mathrm{cam}} + \mathcal{L}_{\mathrm{dep}} + \mathcal{L}_{\mathrm{pts}}\bigr).
	\end{split}
\end{equation}

The first term, weighted by $\lambda_1$, pulls each recovered anchor back to its original AA counterpart, so that the wireless link reproduces the two transmitted anchors faithfully. The second term, weighted by $\lambda_2$, pulls each inferred auxiliary feature back to its AA counterpart within the same group, so that CLIS learns the deep-to-shallow mapping inside each group. The third term, weighted by $\lambda_3$, aggregates the per-view camera, depth, and point-map losses against the ground-truth geometry. $\mathcal{L}_{\mathrm{cam}}$ uses an L1 distance on the pose vector, while $\mathcal{L}_{\mathrm{dep}}$ and $\mathcal{L}_{\mathrm{pts}}$ use the BerHu (reverse Huber) loss~\cite{laina2016deeper}, which behaves as L1 for small errors and as L2 for large ones.

The two stages share \eqref{eq:loss} but differ in which modules are trainable and in how the three weights are balanced. In Stage~I, the DINOv2 tokenizer, the full AA backbone, and the VGGT prediction heads are frozen, the student modules are trained from scratch, and $\lambda_1,\,\lambda_2 \gg \lambda_3$, so that the student first learns SNR- and CBR-aware rate and modulation policies that make the received features faithful to the teacher backbone. In Stage~II, the deep AA layers, the prediction heads, and all student modules are jointly optimized with $\lambda_3 \gg \lambda_1,\,\lambda_2$, so that the transmitted tokens become geometry-optimal rather than only AA-faithful. {\color{blue}Specifically, the AA blocks with $l \leq 17$ are kept frozen and only those with $l \geq 18$ are updated. The frozen blocks determine $\mathbf{z}_4$, $\mathbf{z}_{11}$, and $\mathbf{z}_{17}$, so the shallow anchor and the two layers inferred by CLIS remain unchanged from the teacher. The updated blocks affect only the deep anchor $\mathbf{z}_{23}$, which is thus adapted to the channel under the geometric supervision. Stage~I must precede Stage~II, since the student modules need to be trained before the deep AA blocks and the prediction heads are unfrozen; otherwise, the geometric supervision would reach these pretrained components through randomly initialized student modules.} Throughout both stages, $\gamma$ and $\rho$ are sampled per iteration so that a single model adapts to a wide span of operating conditions.

\subsection{Layer-Adaptive Rate Allocation (LARA)} \label{subsec:mtd-lara}
The four-layer dependency of the DPT Head imposes the effectiveness constraint of Section~\ref{subsec:mtd-vggt}, while the bandwidth of a wireless link does not allow all four layers to be transmitted in full. LARA addresses this tension by first deciding \emph{which} layers to place on the channel and then deciding \emph{how} to split the channel budget between them under the prevailing channel state. We first walk through the analysis that motivates the dual-anchor choice, then describe the LARA module itself.

\textbf{From a single anchor to dual anchors.} The natural starting point under tight bandwidth is to place only the deepest layer $\mathbf{z}_{23}$ on the channel. Two reasons make this an obvious first choice. First, the AA backbone refines features progressively from shallow to deep, so $\mathbf{z}_{23}$ is expected to summarize, at least in part, the information that earlier layers carry. Second, as noted in Section~\ref{subsec:mtd-vggt}, the Camera Head reads the camera token only from $\mathbf{z}_{23}$, so $\mathbf{z}_{23}$ is needed in any case for pose prediction. We tested this single-anchor strategy and found that the recovered geometry is consistently smoothed: depth maps lose texture-level transitions and object boundaries become blurred, even when the channel is noise-free. To understand why, we run three analyses on the four DPT-required layers $\{\mathbf{z}_4, \mathbf{z}_{11}, \mathbf{z}_{17}, \mathbf{z}_{23}\}$.

\begin{figure}[t]
	\centering
	\includegraphics[width=\columnwidth]{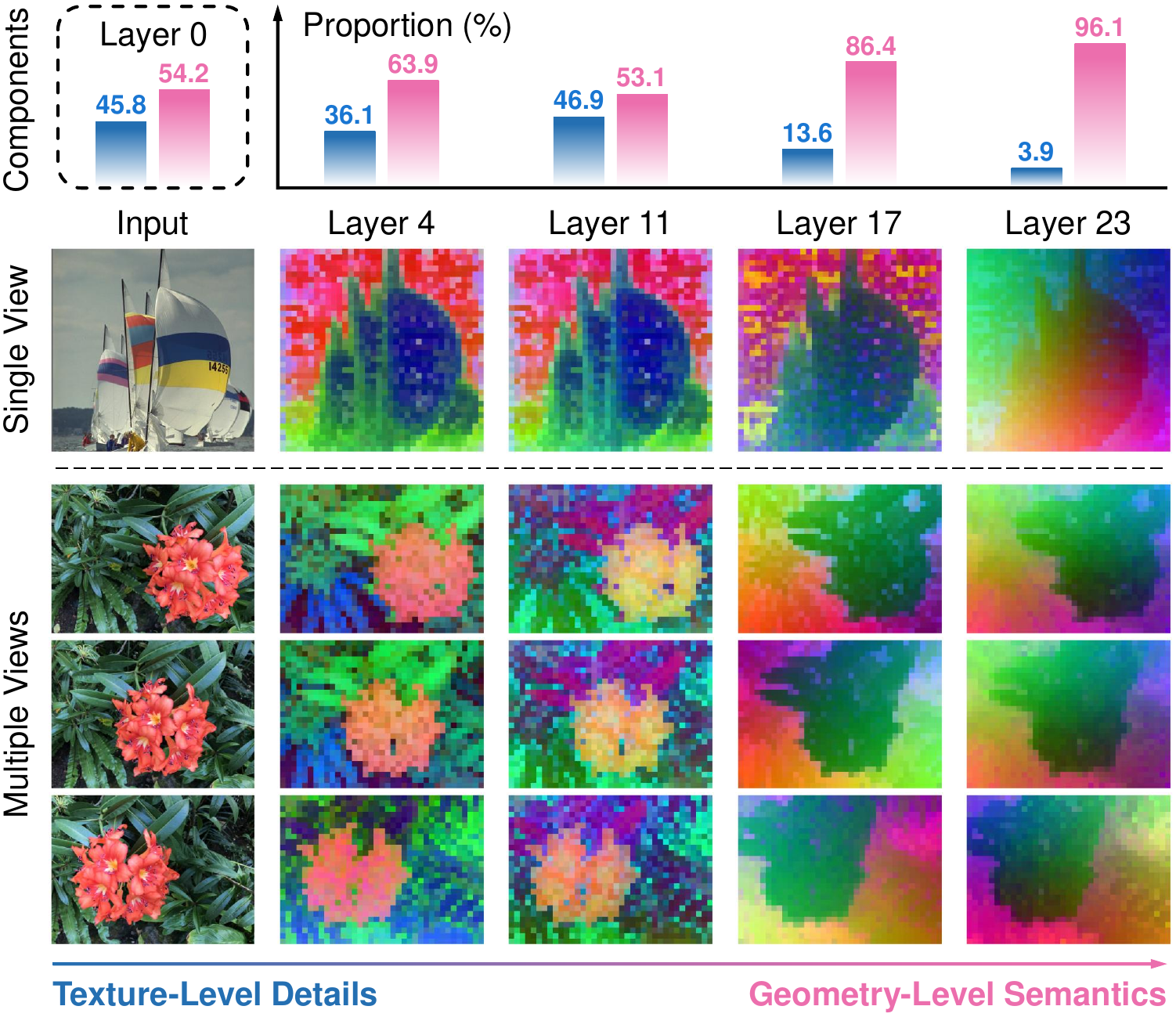}
	\caption{PCA visualization of semantic patch tokens across progressively deeper AA layers. Across both single-view and multi-view inputs, the representations evolve from texture-level details to geometry-level structural semantics, evidencing input-agnostic cross-view spatial reasoning regardless of resolution or camera type.}
	\label{fig:dino}
\end{figure}

We first visualize the leading principal components of each layer through PCA~\cite{bishop2006pattern} in Figure~\ref{fig:dino}. The visualization reveals a clear shift from texture-level patterns at $\mathbf{z}_4$ and $\mathbf{z}_{11}$, where local edges and material boundaries dominate, to geometry-level patterns at $\mathbf{z}_{17}$ and $\mathbf{z}_{23}$, where the patterns align with object shapes and scene layout. The bar chart on top of the figure quantifies this shift{\color{blue}\footnote{\color{blue}The component proportions here are the non-DC and DC (direct current) energy shares in the 2D fast Fourier transform of each layer's patch tokens.}}: the share of texture components drops from $36.1\%$ at $\mathbf{z}_4$ and $46.9\%$ at $\mathbf{z}_{11}$ to only $13.6\%$ at $\mathbf{z}_{17}$ and $3.9\%$ at $\mathbf{z}_{23}$. The deepest layer therefore carries almost no texture content. This explains the blurred geometry we observed: $\mathbf{z}_{23}$ alone cannot supply the texture-level cues that the DPT Head needs to predict sharp depth boundaries and fine point positions. A faithful reconstruction at the receiver needs that a layer rich in texture is transmitted alongside $\mathbf{z}_{23}$.

\begin{figure}[t]
	\centering
	\includegraphics[width=\columnwidth]{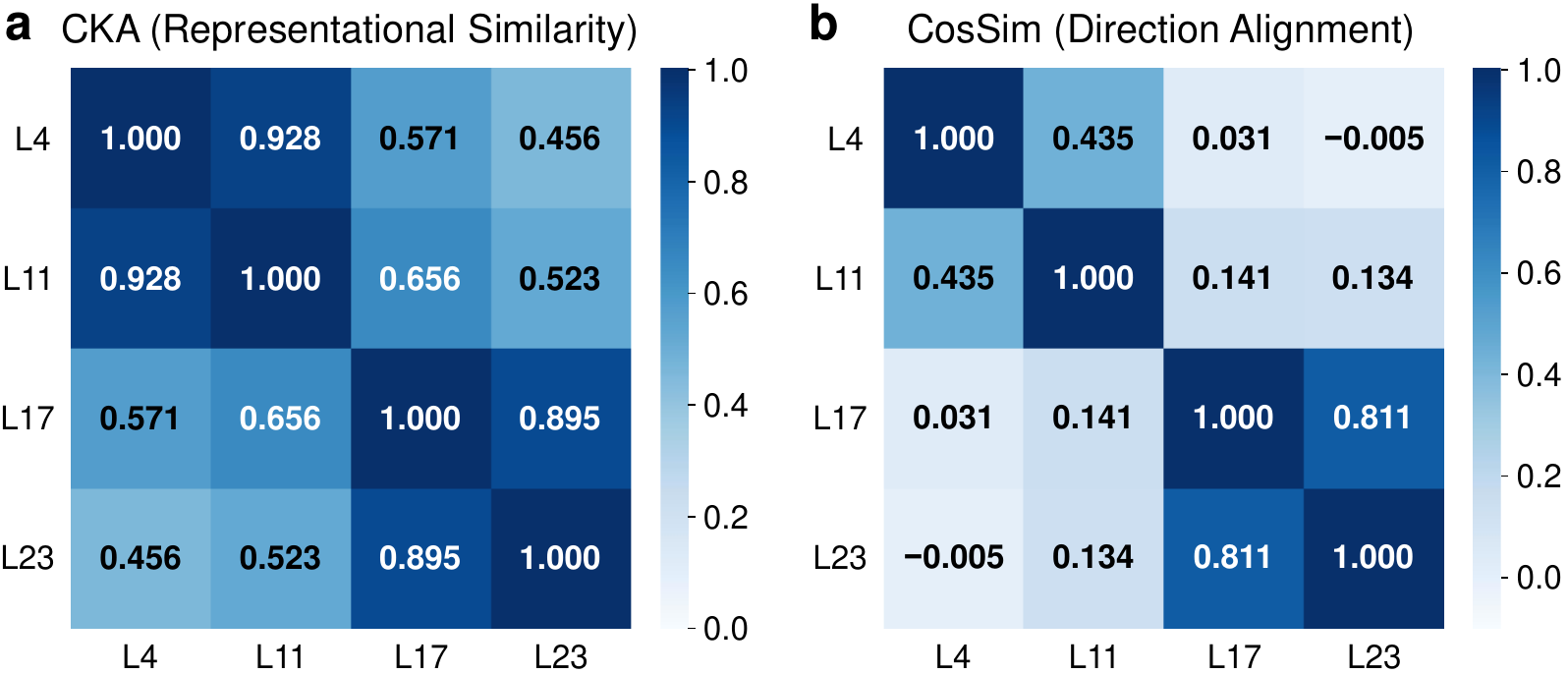}
	\caption{Pairwise layer similarity measured by \textbf{(a)} CKA (representational similarity) and \textbf{(b)} cosine similarity (direction alignment) among layers $4, 11, 17, 23$. Both metrics expose a block pattern across the four layers, with markedly different intra- and inter-group correlations.}
	\label{fig:dino-similarity}
\end{figure}

The two shallow layers $\mathbf{z}_4$ and $\mathbf{z}_{11}$ both carry rich texture content, so the natural question is which one to keep as the shallow companion of $\mathbf{z}_{23}$. We answer this by examining pairwise layer similarity through two complementary measures, namely centered kernel alignment (CKA)~\cite{kornblith2019similarity} that captures representational similarity in a rotation-invariant manner, and cosine similarity (CosSim) that captures directional alignment in the feature space. As reported in Figure~\ref{fig:dino-similarity}, both measures expose a block pattern~\cite{raghu2021vision}: the deep pair $(\mathbf{z}_{17}, \mathbf{z}_{23})$ and the shallow pair $(\mathbf{z}_{4}, \mathbf{z}_{11})$ each form a tight group with high intra-group similarity, while across the two groups the similarity drops sharply, with CosSim between $\mathbf{z}_4$ and $\mathbf{z}_{23}$ close to zero. The four DPT-required layers therefore split into two {\color{blue}groups in terms of representational similarity}, and within each group the two layers carry strongly overlapping information.

This block structure shapes two design decisions. First, VGTT places one anchor from each group on the channel, since {\color{blue}the similarity across the two groups is low}. The deep anchor is set to $\mathbf{z}_{23}$, which carries the most distilled geometric semantics and the camera token already required for pose prediction. The shallow anchor is set to $\mathbf{z}_{11}$ rather than $\mathbf{z}_{4}$, because the recovery of any non-transmitted layer at the receiver is performed in a uniform deep-to-shallow direction along the backbone, and using $\mathbf{z}_{11}$ as the shallow anchor lets the receiver consistently infer the missing auxiliary layer from the deeper one within the same group. Second, the receiver does not need a separate transmission for the auxiliary layers $\mathbf{z}_{17}$ and $\mathbf{z}_{4}$, since the intra-group similarity is high enough that each auxiliary layer can be inferred from its anchor at the receiver; this inference is the role of the CLIS module developed in Section~\ref{subsec:mtd-clis}.

\begin{figure}[t]
	\centering
	\includegraphics[width=0.98\columnwidth]{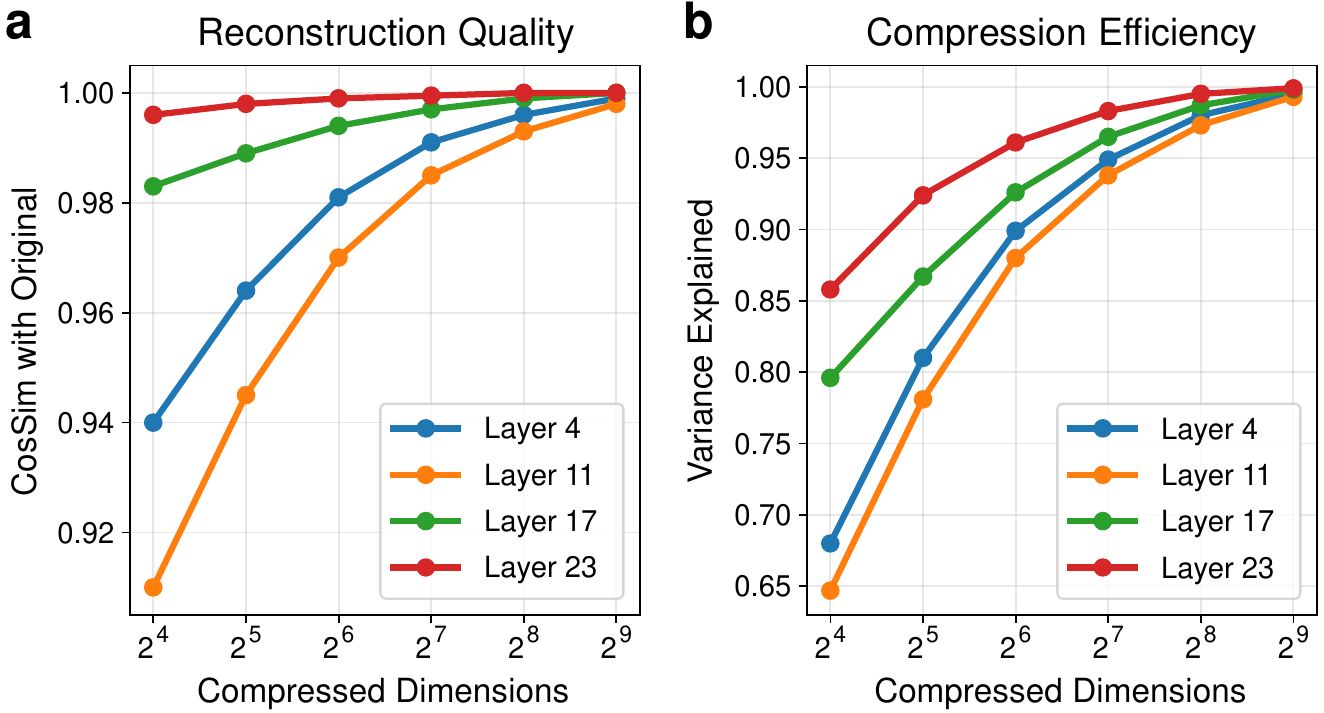}
	\caption{Reconstruction quality and compression efficiency of semantic tokens under PCA compression with bottleneck dimensions $2^{4}$--$2^{9}$. \textbf{(a)} High-level tokens ($\mathbf{z}_{17}, \mathbf{z}_{23}$) retain near-perfect cosine similarity across all bandwidths, while low-level tokens ($\mathbf{z}_{4}, \mathbf{z}_{11}$) degrade sharply at low dimensions. \textbf{(b)} The variance explained by the leading components grows much faster for high-level tokens, indicating a lower intrinsic dimensionality{\color{blue}. The two anchors thus differ in compressibility, which motivates a learned rate split between them}.}
	\label{fig:dino-compress}
\end{figure}

\textbf{From a static split to an adaptive split.} Once the dual-anchor formulation is ready, the bandwidth budget has to be partitioned between $\mathbf{z}_{23}$ and $\mathbf{z}_{11}$. A static partition cannot be adequate because the two anchors behave differently along two axes that both vary at runtime. To make this explicit, we compress each anchor through PCA at a sequence of bottleneck dimensions and evaluate two diagnostics, namely the cosine similarity between the reconstruction and the original feature and the cumulative variance explained by the leading components; the results are reported in Figure~\ref{fig:dino-compress}. At only $2^{4}=16$ retained dimensions, the deep anchor $\mathbf{z}_{23}$ already achieves a CosSim of $0.996$ with the original feature and concentrates $85.8\%$ of its variance in the leading components, so the deep anchor tolerates aggressive rate reduction without losing fidelity. The shallow anchor $\mathbf{z}_{11}$, in contrast, drops to a CosSim of $0.910$ and accumulates only $64.7\%$ of its variance under the same bottleneck, so it needs many more dimensions to be transmitted faithfully. The same pattern shows up against channel noise: the deep anchor, whose information is concentrated in a small number of leading components, recovers more gracefully under additive noise than the shallow one, whose information is spread across a wider range of components. The two diagnostics also confirm the group structure exposed in Figure~\ref{fig:dino-similarity}: the curves of $\mathbf{z}_{17}$ and $\mathbf{z}_{23}$ track each other closely, as do those of $\mathbf{z}_{4}$ and $\mathbf{z}_{11}$, so compressibility itself organizes the layers into a deep group and a shallow group. Both compressibility and noise tolerance depend on $\gamma$ and $\rho$ jointly, so the optimal split between the two anchors shifts with the channel state and cannot be fixed for all.

\textbf{The LARA module.} LARA is a lightweight allocator that observes the channel state and returns the bandwidth share between the two anchors. The module structure is illustrated in Figure~\ref{fig:module}\,\textbf{(a)}. Given the instantaneous SNR $\gamma$ (in dB) and the target CBR $\rho$, LARA forms a two-dimensional input $\mathbf{u} = [\gamma/20,\, \rho]^{\top}$ that scales both quantities to a comparable range, and passes it through a three-layer MLP followed by a sigmoid activation:
\begin{equation}
	\alpha_{\text{raw}} = \sigma\!\bigl(f_{\boldsymbol{\theta}}(\mathbf{u})\bigr), \qquad f_{\boldsymbol{\theta}}: \mathbb{R}^{2} \to \mathbb{R},
\end{equation}
where the MLP $f_{\boldsymbol{\theta}}$ is implemented as $\mathrm{FC}(2,64) \to \mathrm{ReLU} \to \mathrm{FC}(64,32) \to \mathrm{ReLU} \to \mathrm{FC}(32,1)$ and $\sigma(\cdot)$ is the sigmoid. The raw output $\alpha_{\text{raw}} \in (0,1)$ is then linearly mapped into a clamped range so that neither anchor is starved:
\begin{equation}
	\alpha = \alpha_{\min} + (\alpha_{\max} - \alpha_{\min})\,\alpha_{\text{raw}},
\end{equation}
with $[\alpha_{\min}, \alpha_{\max}] = [0.25, 0.9375]$ in our implementation. {\color{blue}The ratio $\alpha$ is the share of the channel budget assigned to the deep anchor, and the rest goes to the shallow anchor. At the target CBR $\rho$, this budget amounts to $D_\rho = \lfloor \rho \times 6p^2 \rceil$ real symbols per token\footnote{\color{blue}Each $p \times p$ patch contains $3p^2 = 588$ real source values and two real symbols form one complex channel use, so the CBR computed over the patch tokens is $\rho \approx D_\rho / (6p^2) = D_\rho / 1176$, and the five CBR values used in the experiments correspond to $D_\rho \in \{32, 64, 128, 256, 512\}$. The camera and register tokens are also transmitted and counted in the channel-use budget, so one view takes $P D_\rho / 2$ complex channel uses, which exceeds the patch-only count by the factor $P/K$, \ie by approximately $0.4\%$ at the input resolution of $518 \times 518$. The reported CBR is computed over patch tokens only, since this overhead is negligible and the baselines do not transmit any special tokens.}, where $\lfloor \cdot \rceil$ denotes rounding to the nearest integer. For the default bottleneck dimension $D = 512$, it never exceeds $D$ and equals it at the largest CBR of $0.435$.} LARA does not modify any token directly; instead, {\color{blue}$\alpha$ drives} a binary rate mask that is applied to the modulated symbols at the transmitter and to their received counterparts at the receiver. {\color{blue}Among the $D$ bottleneck dimensions of each anchor, the mask keeps the leading ones up to a boundary, which is set to $\alpha D_\rho$ for the deep anchor and to $(1-\alpha) D_\rho$ for the shallow anchor.} The actual value of $\alpha$ produced by LARA depends on the channel state and is learned from the geometry losses during training, as detailed below.

{\color{blue}During training, each step operates in one of two modes with equal probability, referred to as the \emph{sampling mode} and the \emph{learning mode}. In the sampling mode, $\alpha$ is drawn uniformly at random from $[\alpha_{\min}, \alpha_{\max}]$, and the binary mask is applied directly. LARA is not involved and receives no gradient. This mode trains the codec under all allocation ratios that LARA may output, analogous to randomly sampling $\gamma$ and $\rho$ at each training step. In the learning mode, $\alpha$ is produced by LARA, and the mask boundary is relaxed to make it differentiable with respect to $\alpha$. The sharp transition from $1$ to $0$ at the boundary is replaced with a linear ramp of width $W_{\rho}$ dimensions, so that the amplitude changes smoothly near the boundary. Concretely, the transmit amplitude of dimension $k$ in the deep anchor is scaled by
\begin{equation}\label{eq:ramp23}
	r_{23}[k] = \mathrm{clip}\!\left(\frac{\alpha \, D_\rho - k}{W_{\rho}},\; 0,\; 1\right),
\end{equation}
and dimension $k$ in the shallow anchor is scaled by
\begin{equation}\label{eq:ramp11}
	r_{11}[k] = \mathrm{clip}\!\left(\frac{(1-\alpha) \, D_\rho - k}{W_{\rho}},\; 0,\; 1\right),
\end{equation}
where $W_{\rho} = 0.08\,D_\rho$ is the ramp width for both amplitude scaling factors $r_{23}[k]$ and $r_{11}[k]$, and $\mathrm{clip}(x, 0, 1)$ clamps $x$ to the interval $[0, 1]$. When $\alpha$ changes, the ramp position shifts accordingly, and the amplitudes of the dimensions within the ramp change continuously. The geometry loss is therefore a continuous function of $\alpha$, and the gradient reaches the LARA parameters $\boldsymbol{\theta}$ by backpropagation through the masked symbols, so that LARA learns the channel-conditioned allocation policy without any direct supervision on $\alpha$ itself. Both modes are necessary. Without the sampling mode, the codec would only be trained near LARA's current preferred ratio and could fail at other ratios as the channel state changes. Without the learning mode, LARA would never participate in the forward pass and its parameters would not be updated. The range $[\alpha_{\min}, \alpha_{\max}]$ is the same in both modes and matches LARA's output range, so every ratio that LARA can produce is covered by the codec training.}

{\color{blue}At inference, $\alpha$ is produced by LARA, the ramp is turned off, and the mask returns to the binary form, which is specified as follows.} The allocator maps $\alpha$ to the integer per-anchor dimensions
\begin{equation} \label{eq:lara-dim}
	d_{23} = \lfloor \alpha\,{\color{blue}D_\rho} \rceil, \qquad d_{11} = {\color{blue}D_\rho} - d_{23},
\end{equation}
where the clamping ensures $d_{23} \geq 128$ and $d_{11} \geq 32$ {\color{blue}at the largest budget $D_\rho = D = 512$}. The {\color{blue}binary} mask keeps the first $d_{23}$ dimensions of the deep anchor and the first $d_{11}$ dimensions of the shallow anchor, sets the rest to zero on transmission, and suppresses the corresponding noise terms on reception. {\color{blue}The number of transmitted symbols is therefore always an integer.}

\subsection{Dual-Level Channel Modulation (DLCM)} \label{subsec:mtd-dlcm}
LARA decides how many channel symbols each anchor receives, after which the neural JSCC encoders (Section~\ref{subsec:mtd-arch}) compress the two anchors into the bottleneck representations $\mathbf{y}_{23}$ and $\mathbf{y}_{11}$. What remains is to protect these representations against channel impairments before they enter the channel. This is the role of DLCM, which acts directly on the compressed anchors and follows the same dual-level structure as LARA, so that the two anchors are processed in parallel from compression to demodulation.

\textbf{Two independent modulation paths.} A single shared modulator applied to both compressed anchors $\mathbf{y}_{23}$ and $\mathbf{y}_{11}$ is not adequate, for two reasons. First, the two anchors carry information with different statistical character: $\mathbf{y}_{23}$ concentrates almost all of its energy in a small number of leading dimensions, while $\mathbf{y}_{11}$ spreads its energy more evenly across the bottleneck, as already illustrated in Figure~\ref{fig:dino-compress}. A single set of channel-conditioned gains would either over-protect the concentrated anchor or under-protect the spread one. Second, the deep anchor inherits a structural vulnerability from VGGT: the camera token sits as a single token per view inside $\mathbf{z}_{23}$, and the Camera Head reads only this token to regress the per-view pose. There is no spatial redundancy to absorb channel impairments on this token, so even moderate noise on its symbols can shift the predicted pose; the resulting pose error then cascades into the point map and depth predictions, where coordinate frames misalign across views and point clouds fragment along view boundaries. DLCM addresses both concerns with two structurally identical but parameter-independent paths, where the high-level path acts on $\mathbf{y}_{23}$ and the low-level path on $\mathbf{y}_{11}$, and both paths take the same SNR scalar $\gamma$ as side information. Each path follows the Channel ModNet~\cite{yang2024swinjscc}, which we instantiate as a cascade of $L_{\mathrm{m}} = 7$ stages followed by a final sigmoid gating. The two paths therefore share the same form,
\begin{equation}
	\mathbf{s}_{23} = \mathrm{DLCM}_{\mathrm{H}}(\mathbf{y}_{23}; \gamma), \qquad \mathbf{s}_{11} = \mathrm{DLCM}_{\mathrm{L}}(\mathbf{y}_{11}; \gamma),
\end{equation}
but learn separate weights that adapt to the statistics of their respective anchors. The structure of both modulation paths is shown in Figure~\ref{fig:module}\,\textbf{(b)}.

\textbf{Stage-wise cascade.} Within one path, let $\mathbf{y} \in \mathbb{R}^{P \times D}$ denote the input anchor (we drop the layer subscript when describing a single path). The cascade first lifts $\mathbf{y}$ into a hidden dimension $H_m = \lceil 1.5 D \rceil$ through a linear layer, producing $\mathbf{h}_0 = \mathbf{y}\mathbf{W}_0^\top${\color{blue}, where $\mathbf{W}_0\in\mathbb R^{H_m\times D}$, and $\lceil \cdot \rceil$ denotes the ceiling function}. The hidden state is then iteratively gated by SNR-conditioned modulation vectors and refined by linear layers:
\begin{equation}
	\mathbf{h}_{\ell}
	= \bigl(\mathbf{h}_{\ell-1} \odot \mathbf{m}_{\ell}(\gamma)^\top\bigr)
	\mathbf{W}_{\ell}^\top,
	\qquad \ell = 1, 2, \ldots, L_{\mathrm{m}},
\end{equation}
where $\odot$ denotes element-wise multiplication broadcast across the $P$ token positions, $\mathbf{W}_{\ell} \in \mathbb{R}^{H_m \times H_m}$ are learnable linear layers for $\ell < L_{\mathrm{m}}$ and $\mathbf{W}_{L_{\mathrm{m}}} \in \mathbb{R}^{D \times H_m}$ projects the hidden state back to the bottleneck dimension. The modulation vector $\mathbf{m}_{\ell}(\gamma) \in \mathbb{R}^{H_m}$ at stage $\ell$ is produced by an adaptive modulator, implemented as a three-layer MLP that maps the scalar $\gamma$ to a per-dimension gain in $(0, 1)^{H_m}$:
\begin{equation}
	\mathbf{m}_{\ell}(\gamma) = \sigma\!\bigl(\mathbf{W}^{\mathrm{m}}_{\ell,3}\,\mathrm{ReLU}\bigl(\mathbf{W}^{\mathrm{m}}_{\ell,2}\,\mathrm{ReLU}\bigl(\mathbf{W}^{\mathrm{m}}_{\ell,1}\,\gamma\bigr)\bigr)\bigr).
\end{equation}

The cascade output $\mathbf{h}_{L_{\mathrm{m}}} \in \mathbb{R}^{P \times D}$ is finally squashed by a sigmoid into a per-position, per-dimension gating tensor {\color{blue}$\mathbf{g}(\mathbf{y}; \gamma) = \sigma(\mathbf{h}_{L_{\mathrm{m}}}) \in (0, 1)^{P \times D}$, which depends on the SNR and, through $\mathbf{h}_0$, on each input token}, and the modulated anchor is obtained by an element-wise gating
\begin{equation} \label{eq:dlcm-gate}
	\mathbf{s} = \mathbf{y} \odot \mathbf{g}({\color{blue}\mathbf{y};\,}\gamma).
\end{equation}

The cascade thus exposes the modulation policy to the SNR through seven stages of conditioned gating, while the final sigmoid keeps the modulation amplitude bounded so that DLCM only reshapes the anchor along the feature dimension without expanding its dynamic range.

\textbf{Symmetric demodulation at the receiver.} The receiver mirrors the transmitter with a structurally identical demodulator, denoted as the Dual-Level Channel Demodulator (DLCD) in Section~\ref{subsec:mtd-arch}. DLCD also consists of two parameter-independent paths and follows the same Channel ModNet cascade as DLCM, but its weights are trained jointly with the rest of VGTT rather than tied to those of DLCM. Conditioned on the prevailing SNR $\gamma$, DLCD applies a path-specific gating to each received stream so as to undo the SNR-conditioned reshaping introduced at the transmitter and to suppress the contribution of channel symbols whose useful content has been overwhelmed by noise. The two paths of DLCD operate on $\hat{\mathbf{s}}_{23}$ and $\hat{\mathbf{s}}_{11}$, respectively, and produce the demodulated anchors $\hat{\mathbf{y}}_{23}$ and $\hat{\mathbf{y}}_{11}$ that are subsequently fed to the shared JSCC decoder $\mathcal{D}$. Because the two ends share the SNR but not the weights, DLCM and DLCD jointly learn to communicate through an SNR-indexed family of coding policies rather than a fixed encoder-decoder pair.

\subsection{Cross-Layer Inverse Solver (CLIS)} \label{subsec:mtd-clis}
The DPT Head requires features $\{\mathbf{z}_4, \mathbf{z}_{11}, \mathbf{z}_{17}, \mathbf{z}_{23}\}$, but only the two anchors $\mathbf{z}_{11}$ and $\mathbf{z}_{23}$ traverse the channel. The receiver must therefore reconstruct the two non-transmitted layers $\mathbf{z}_{17}$ and $\mathbf{z}_{4}$ locally, without any further channel use. As anticipated in Section~\ref{subsec:mtd-lara}, this reconstruction is performed in a uniform deep-to-shallow direction within each group: $\mathbf{z}_{17}$ is inferred from $\hat{\mathbf{z}}_{23}$ and $\mathbf{z}_{4}$ from $\hat{\mathbf{z}}_{11}$. The choice of direction is supported by the similarity values reported in Figure~\ref{fig:dino-similarity}, namely $\mathrm{CKA}(\mathbf{z}_{17}, \mathbf{z}_{23}) = 0.895$ and $\mathrm{CKA}(\mathbf{z}_{4}, \mathbf{z}_{11}) = 0.928$, both close to one, while across-group CKA values are much lower. Each auxiliary layer can therefore be predicted from its same-group anchor with reasonable fidelity.

\textbf{Two parallel solvers.} CLIS instantiates this inference with two parallel solvers, one per group:
\begin{equation}
	\hat{\mathbf{z}}_{17} = g_{\boldsymbol{\phi}_{17}}\bigl(\hat{\mathbf{z}}_{23}\bigr), \qquad \hat{\mathbf{z}}_{4} = g_{\boldsymbol{\phi}_{4}}\bigl(\hat{\mathbf{z}}_{11}\bigr),
\end{equation}
where each inverse solver $g_{\boldsymbol{\phi}}$ is a two-layer MLP, specifically $\mathrm{LN}(2C) \to \mathrm{FC}(2C, 2C) \to \mathrm{GELU} \to \mathrm{FC}(2C, 2C)$, applied independently to every token position and every frame. The two solvers share the same structure but keep parameters independent, so that each one specializes to the deep-to-shallow mapping inside its own group. See Figure~\ref{fig:module}\,\textbf{(c)}.

\textbf{No residual connection.} The mapping in each solver is intentionally non-residual: the input anchor is not added back to the output of the second linear layer. The reason is a strong norm asymmetry between the deep anchor and the shallow auxiliary inside the AA backbone. Empirically, $\|\mathbf{z}_{23}\| \approx 146$ and $\|\mathbf{z}_{4}\| \approx 6.6$, a gap of roughly twenty times in feature magnitude. A residual path from $\hat{\mathbf{z}}_{23}$ to $\hat{\mathbf{z}}_{4}$ would let the large-norm anchor dominate the output and erase the small-norm shallow signal that the DPT Head relies on. The non-residual MLP forces each solver to produce the auxiliary feature in its native scale, recovering the structural information of the shallow layer rather than copying through the deep anchor.
\section{Experiments}
\label{sec:exp}

\subsection{Experiment Setups}
\label{subsec:exp-setup}

\begin{figure}[t]
	\centering
	\includegraphics[width=\columnwidth]{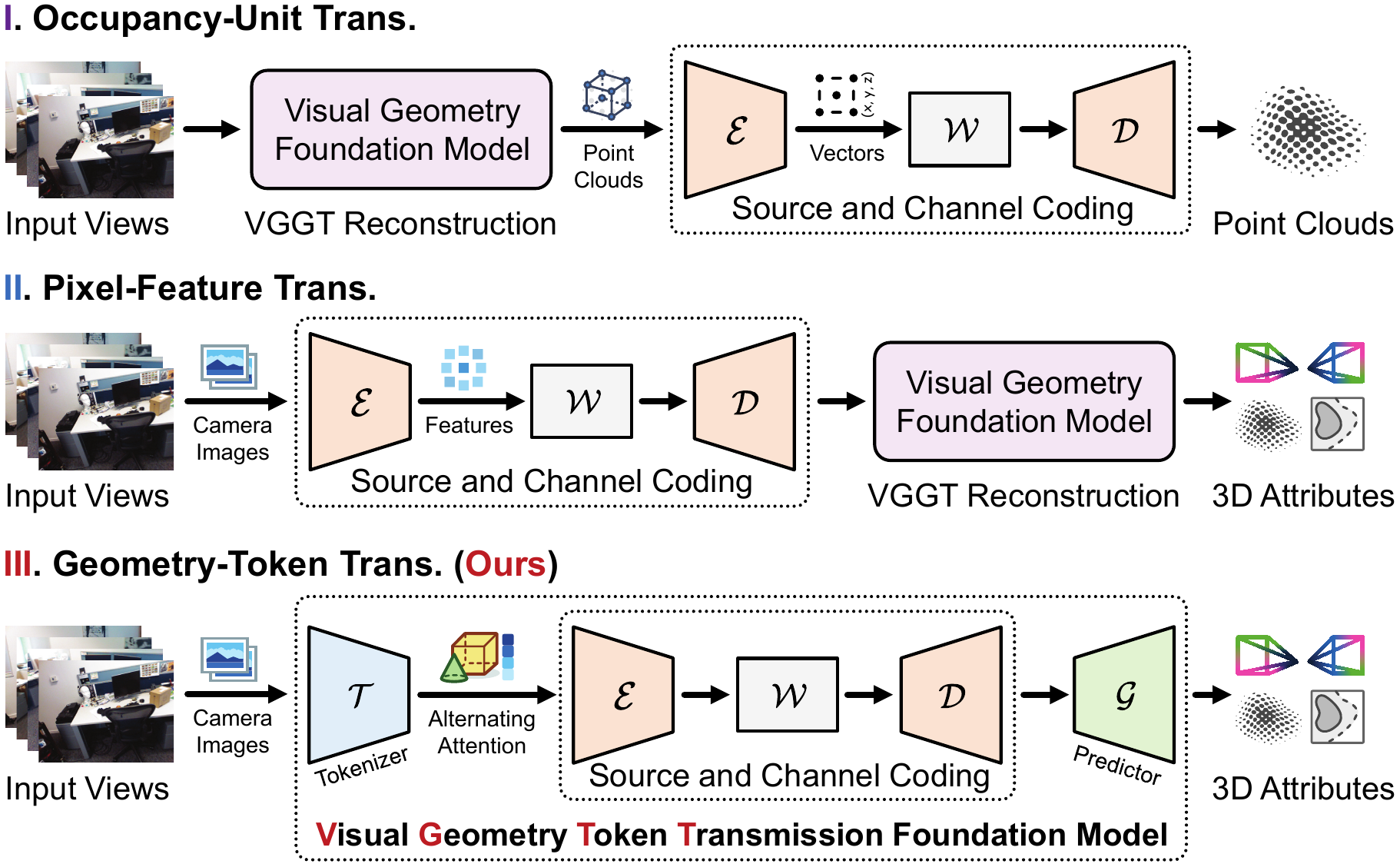}
	\caption{{\color{blue}Comparisons between technical frameworks of the three paradigms. In occupancy-unit transmission (\textcolor[HTML]{660874}{Paradigm~I}), a visual geometry foundation model such as VGGT first reconstructs point clouds from the input views, which are then delivered through source and channel coding. In pixel-feature transmission (\textcolor[HTML]{003399}{Paradigm~II}), the camera views are delivered first, and the model then reconstructs the 3D attributes from the recovered views. In both paradigms, reconstruction and transmission are two separate stages. In our VGTT (\textcolor[HTML]{8B0012}{Paradigm~III}), the tokenizer $\mathcal{T}$ and the alternating attention produce the geometry tokens, the source and channel coding acts on these tokens, and the predictor $\mathcal{G}$ outputs the 3D attributes. $\mathcal{E}$, $\mathcal{W}$, and $\mathcal{D}$ denote the encoder, the wireless channel, and the decoder, respectively.}}
	\label{fig:para_comp}
\end{figure}

\begin{figure*}[t]
	\centering
	\includegraphics[width=\textwidth]{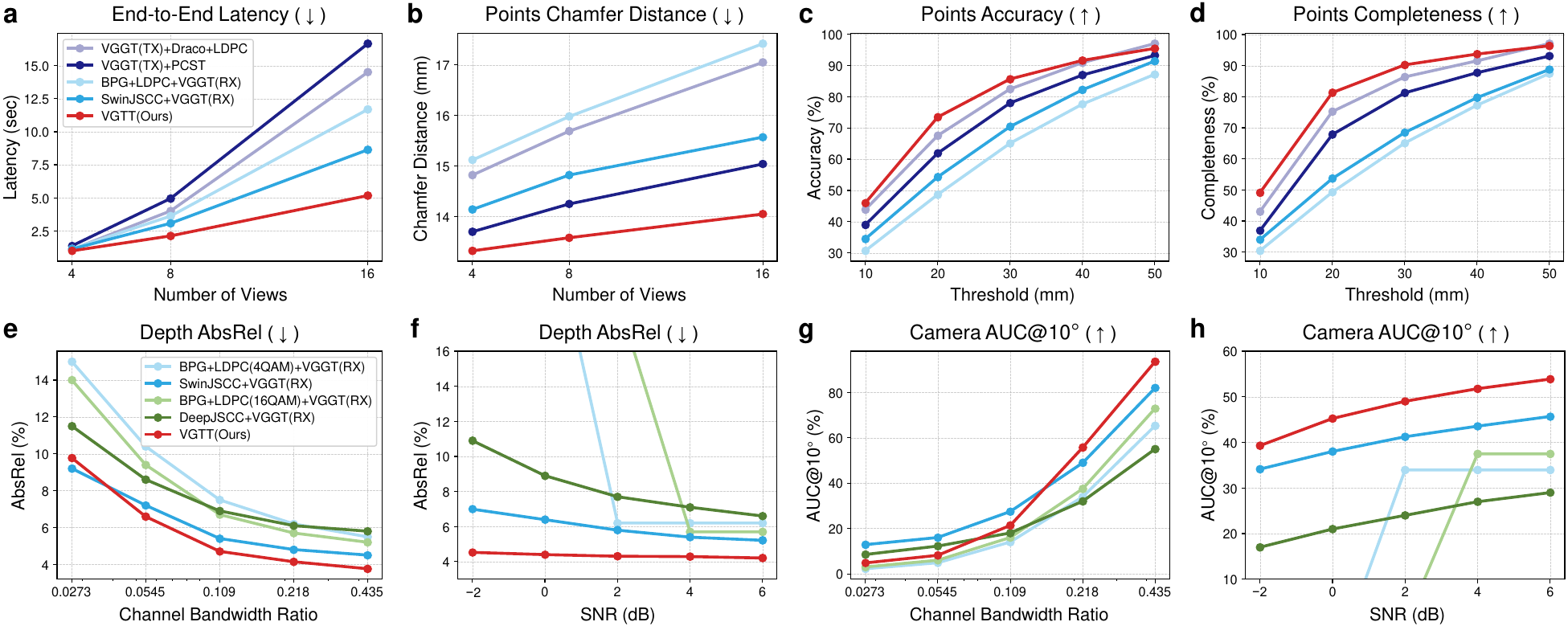}
	\caption{Comparisons between occupancy-unit and pixel-feature baselines and our method on DTU. Ground-truth references not provided by the benchmark are obtained from VGGT. {\color{blue}Panels \textbf{(c)} and \textbf{(d)} report results with 8 input views, and \textbf{(e)}--\textbf{(h)} with 4 views.} \textbf{(a)}~The end-to-end latency, covering transmitter-side encoding, wireless transmission, and receiver-side decoding, grows much more slowly with the number of views for VGTT than for all competing pipelines, yielding a latency profile well aligned with the responsiveness demands of immersive applications. \textbf{(b)}--\textbf{(d)}~VGTT consistently achieves the best geometric fidelity on reconstructed point maps. \textbf{(e)}~and~\textbf{(g)}~VGTT maintains lower pixel-wise depth error (AbsRel) and higher camera-pose AUC@$10^{\circ}$ than all baselines generally, evidencing stronger bandwidth efficiency. \textbf{(f)}~and~\textbf{(h)}~VGTT degrades the most gracefully as SNR drops and remains stable even at negative SNRs, where baselines degrade largely.}
	\label{fig:8-figs}
\end{figure*}

\subsubsection{Datasets}
\label{subsubsec:datasets}
Our VGTT is mainly trained on DTU~\cite{jensen2014large}, ScanNet++~\cite{yeshwanth2023scannet++}, and CO3Dv2~\cite{reizenstein2021common}, and to a much lesser extent on ETH3D~\cite{schops2017multi} and Mip-NeRF~360~\cite{barron2022mip}; the remaining datasets, including Tanks\&Temples~\cite{knapitsch2017tanks}, RealEstate10K~\cite{zhou2018stereo}, KITTI~\cite{geiger2013vision}, NYU~\cite{silberman2012indoor}, and Sintel~\cite{butler2012naturalistic}, serve primarily for evaluation. Evaluation datasets on which VGTT is exclusively trained are marked as \emph{within-domain}, those on which it is only partly trained as \emph{cross-domain}, and unseen datasets whose appearance and geometry largely differ from the training data as \emph{out-of-domain}. Each multi-view sequence consists of 4 to 16 input views, randomly selected following the view-sampling algorithm in~\cite{keetha2025mapanything}.

\subsubsection{Baselines}
\label{subsubsec:baselines}
For fairness and comparability, we construct VGGT-coupled variants of the existing transmission paradigms. Under the \emph{occupancy-unit} paradigm, VGGT is applied at the transmitter to convert input views into a dense point cloud delivered over the channel, yielding two concrete methods: VGGT(TX)+Draco+LDPC, in which Draco~\cite{draco} performs source coding and channel transmission is performed with low-density parity-check (LDPC) coding\cite{richardson2018design} and quadrature amplitude modulation (QAM)~\cite{gallager2008principles}; and VGGT(TX)+PCST~\cite{zhang2025deep, lyu2025pcst}. Under the \emph{pixel-feature} paradigm, multi-view images are transmitted and recovered first, then VGGT is invoked at the receiver to predict the geometry, yielding BPG+LDPC+VGGT(RX)~\cite{bpg}, DeepJSCC+VGGT(RX)~\cite{bourtsoulatze2019deep}, and SwinJSCC+VGGT(RX)~\cite{yang2024swinjscc}. {\color{blue}The technical frameworks of these baselines and our VGTT are compared in Figure~\ref{fig:para_comp}.} For brevity, we omit the ``VGGT'' notation hereafter.

\subsubsection{Evaluation Metrics}
\label{subsubsec:metrics}
The main metrics used for performance evaluation are summarized below.

\textbf{Point cloud quality} is primarily measured by AUC@$\tau$\,cm ($\%, \uparrow$). In its general definition, the Area Under the Curve (AUC) represents the normalized area under a cumulative-accuracy curve that plots the fraction of estimates whose error falls below an increasing threshold against the threshold itself, and can be specialized to any task whose error admits an interpretable unit, \eg distance for point clouds, angle for camera poses, or pixel for optical flow. Specialized to point clouds, AUC@$5$\,cm and AUC@$10$\,cm integrate the curve up to a nearest-neighbor distance of $5$\,cm and $10$\,cm respectively. As complementary indicators, the Chamfer Distance (CD) ($\downarrow$) reports the bidirectional nearest-neighbor distance and is decomposed into Accuracy ($\downarrow$), the mean nearest-neighbor distance from predicted to ground-truth points, and Completeness ($\downarrow$), the mean nearest-neighbor distance from ground-truth to predicted points. {\color{blue}Both can also be reported at a distance threshold $\tau$, as the percentage of predicted points within $\tau$ of the ground truth and the percentage of ground-truth points within $\tau$ of the prediction ($\%, \uparrow$).}

\textbf{Camera pose accuracy} is evaluated using AUC@$\tau^{\circ}$ ($\%, \uparrow$), specialized to angular thresholds: AUC@$10^{\circ}$ and AUC@$30^{\circ}$ integrate the curve up to $10^{\circ}$ and $30^{\circ}$ respectively over the joint of the Relative Rotation Error (RRE) ($^{\circ}, \downarrow$) and the Relative Translation Error (RTE) ($^{\circ}, \downarrow$), the relative angular errors in rotation and translation per image pair.

\textbf{Depth map accuracy} is assessed by the Absolute Relative error (AbsRel) ($\downarrow$), the Root Mean Square Error (RMSE) ($\downarrow$), and the inlier ratio $\delta_{1}$ ($\%, \uparrow$). AbsRel reports the per-pixel relative deviation between predicted and ground-truth depths, RMSE summarizes the absolute deviation in metric units, and $\delta_{1}$ counts the fraction of pixels whose depth ratio to ground truth, in either direction, stays within a factor of $1.25$.

\subsubsection{Implementation Details}
\label{subsubsec:impl}

All experiments are conducted on NVIDIA A800~(40\,GB) GPUs paired with an Intel Xeon Gold 6330 CPU. All SSCC baselines (\ie Draco+LDPC and BPG+LDPC) use the 5G NR LDPC specification implemented via Sionna~\cite{hoydis2022sionna}: compressed bitstreams are encoded into LDPC codewords, modulated onto QAM symbols, transmitted through AWGN or Rayleigh-faded channels, demodulated with soft-decision (LLR) outputs, and decoded. Stage~I distills for $200$ epochs with peak learning rate $1\times 10^{-4}$, and Stage~II finetunes for $100$ epochs with peak learning rate $1\times 10^{-5}$, initialized from the best Stage~I checkpoint. Both stages use AdamW with weight decay $0.05$ and a cosine scheduler with $1000$-iteration linear warmup{\color{blue}, which is restarted at the beginning of Stage~II. The loss weights $(\lambda_1, \lambda_2, \lambda_3)$ are set to $(1, 0.5, 0.1)$ in Stage~I and $(0.1, 0.1, 1)$ in Stage~II}. Input frames are resized to a maximum dimension of $518$ pixels.

\subsection{Experiment Results}
\label{subsec:exp-result}

We evaluate VGTT against established baselines, and organize the results around the five design pillars stated in Section~\ref{sec:introduction}: bandwidth efficiency, end-to-end latency, geometric fidelity, channel robustness, and task versatility.

\textbf{Bandwidth efficiency.} Figure~\ref{fig:8-figs}\,\textbf{(e)} and \textbf{(g)} fix the SNR at $10$\,dB and sweep the CBR from $0.0273$ to $0.435$, a $16\times$ range in transmitted symbols per source dimension. As the CBR grows, VGTT's depth AbsRel decreases from $9.77\%$ to $3.76\%$ and the camera AUC@$10^{\circ}$ rises from $4.82\%$ to $93.57\%$. From CBR$\,=\,0.109$ onward, the regime covering practical bandwidth budgets of immersive applications, VGTT achieves the lowest AbsRel and the highest AUC over all pixel-feature baselines by a clear margin; at CBR$\,=\,0.435$, VGTT reaches $3.76\%$ AbsRel and $93.57\%$ AUC against $4.50\%$ and $81.99\%$ for SwinJSCC. At the most aggressive CBR of $0.0273$, the bottleneck shrinks below the usable range of the camera token, and VGTT lags behind SwinJSCC in pose accuracy while keeping AbsRel competitive ($9.77\%$ versus $9.20\%$); this is an inherent limit of any scheme conveying camera parameters through compact symbolic features rather than full image domains, and VGTT is designed for the practical CBR regime above this floor.

\begin{table}[!t]
	\centering
	\caption{Multi-view point cloud reconstruction on standard test sets. We report AUC@5/10\,cm (\%, $\uparrow$). Benchmarks are grouped into \emph{within-domain}, \emph{cross-domain}, and \emph{out-of-domain}, and all methods are evaluated under 4, 8, and 16 input views. For fairness, comparisons are restricted to JSCC-based baselines. Best results are in \textbf{bold}.}
	\label{tab:vgst_auc}
	\setlength{\tabcolsep}{10pt}
	\begin{tabular}{l ccc}
		\toprule
		\multicolumn{4}{c}{ScanNet++~\cite{yeshwanth2023scannet++} (SNR$\,=-2$\,dB, within-domain)} \\
		\midrule
		Method            & 4 views        & 8 views        & 16 views       \\
		\midrule
		VGGT (TX) + PCST     & 17/29          & 13/24           & 10/20            \\
		DeepJSCC + VGGT (RX)     & 10/16          & 6/11           & 3/7            \\
		SwinJSCC + VGGT (RX)     & 17/28          & 12/23          & 9/19           \\
		\rowcolor{gray!10}
		VGTT (Ours)       & \textbf{20/32} & \textbf{16/27} & \textbf{13/24} \\
		\midrule\midrule
		\multicolumn{4}{c}{ETH3D~\cite{schops2017multi} (SNR$\,=4$\,dB, cross-domain)} \\
		\midrule
		Method            & 4 views        & 8 views        & 16 views       \\
		\midrule
		VGGT (TX) + PCST     & 22/33          & 18/28           & 13/24            \\
		DeepJSCC + VGGT (RX)     & 14/20          & 10/15          & 6/11           \\
		SwinJSCC + VGGT (RX)     & 21/32          & 16/28          & 12/22          \\
		\rowcolor{gray!10}
		VGTT (Ours)       & \textbf{24/36} & \textbf{20/31} & \textbf{16/27} \\
		\midrule\midrule
		\multicolumn{4}{c}{Tanks\&Temples~\cite{knapitsch2017tanks} (SNR$\,=10$\,dB, out-of-domain)} \\
		\midrule
		Method            & 4 views        & 8 views        & 16 views       \\
		\midrule
		VGGT (TX) + PCST     & 20/31          & 18/29           & 16/28            \\
		DeepJSCC + VGGT (RX)     & 11/16   & 9/15   & 8/14   \\
		SwinJSCC + VGGT (RX)     & 17/28  & 16/27   & 15/26  \\
		\rowcolor{gray!10}
		VGTT (Ours)       & \textbf{21/33}  & \textbf{20/32}  & \textbf{19/31}   \\
		\bottomrule
	\end{tabular}
\end{table}

\begin{table}[!t]
	\centering
	\caption{Zero-shot monocular depth estimation on standard test sets. We report absolute relative error AbsRel ($\downarrow$) and threshold accuracy $\delta_{1}$ ($\%, \uparrow$, the percentage of inlier points within a 1.25-factor of ground-truth depth, \aka $\delta<1.25$). For comparability, comparisons exclude occupancy-unit baselines. Best results are in \textbf{bold}.}
	\label{tab:vgst_depth}
	\setlength{\tabcolsep}{3.8pt}
	\begin{tabular}{l cc cc cc}
		\toprule
		\multirow{2.5}{*}{Method}
		& \multicolumn{2}{c}{KITTI~\cite{geiger2013vision}}
		& \multicolumn{2}{c}{NYU~\cite{silberman2012indoor}}
		& \multicolumn{2}{c}{Sintel~\cite{butler2012naturalistic}} \\
		\cmidrule(lr){2-3} \cmidrule(lr){4-5} \cmidrule(lr){6-7}
		& AbsRel & $\delta_{1}$ & AbsRel & $\delta_{1}$ & AbsRel & $\delta_{1}$ \\
		\midrule
		DeepJSCC + VGGT  & 0.124          & 62.04          & 0.093          & 63.04          & 0.706          & 43.96          \\
		SwinJSCC + VGGT  & 0.102          & 80.70          & 0.076          & 82.00          & 0.578          & 57.19          \\
		\rowcolor{gray!10}
		VGTT (Ours)           & \textbf{0.088} & \textbf{87.69} & \textbf{0.066} & \textbf{89.11} & \textbf{0.501} & \textbf{62.14} \\
		\bottomrule
	\end{tabular}
\end{table}

\textbf{Competitive latency.} Figure~\ref{fig:8-figs}\,\textbf{(a)} reports the end-to-end latency from transmitter-side encoding through wireless transmission to receiver-side decoding, as the number of input views grows from 4 to 16. The slope of the latency curve, rather than the absolute value at any single point, distinguishes the paradigms. VGTT grows from $1.00$\,s at 4 views to $5.18$\,s at 16 views, while the baselines grow to $14.52$\,s for Draco+LDPC, $16.67$\,s for PCST, $11.70$\,s for BPG+LDPC, and $8.65$\,s for SwinJSCC. The gap widens with the number of views because occupancy-unit baselines run the full VGGT pipeline at the transmitter before serialization and transmission, while pixel-feature baselines defer the 2D-to-3D reconstruction to the receiver and re-run a multi-view inference there; both incur view-dependent computation outside the transmission stage. VGTT, in contrast, amortizes cross-view reasoning into one feed-forward pass at the transmitter and reduces the receiver to a single prediction-head forward, scaling with the number of views that immersive applications commonly demand.

\begin{table}[!t]
	\centering
	\caption{Multi-view camera pose estimation on standard test sets. We report AUC@$30^{\circ}$ ($\%, \uparrow$) together with relative rotation error RRE ($^{\circ}, \downarrow$) and relative translation error RTE ($^{\circ}, \downarrow$). On RealEstate10K, RRE and RTE are computed between consecutive video frames rather than multi-view pairs, hence their much smaller values. For comparability, comparisons exclude occupancy-unit baselines. Best results are in~\textbf{bold}.}
	\label{tab:vgst_pose}
	\setlength{\tabcolsep}{12.8pt}
	\begin{tabular}{l ccc}
		\toprule
		\multicolumn{4}{c}{CO3Dv2~\cite{reizenstein2021common} (SNR$\,=-2$\,dB, within-domain)} \\
		\midrule
		Method                & AUC@$30^{\circ}$ & RRE            & RTE             \\
		\midrule
		DeepJSCC + VGGT  & 52.56            & 9.256          & 14.208          \\
		SwinJSCC + VGGT  & 71.07            & 4.629          & 7.105           \\
		\rowcolor{gray!10}
		VGTT (Ours)           & \textbf{78.21}   & \textbf{3.642} & \textbf{5.590}  \\
		\midrule\midrule
		\multicolumn{4}{c}{Mip-NeRF~360~\cite{barron2022mip} (SNR$\,=4$\,dB, cross-domain)} \\
		\midrule
		Method                & AUC@$30^{\circ}$ & RRE            & RTE             \\
		\midrule
		DeepJSCC + VGGT  & 65.14            & 2.789          & 4.486           \\
		SwinJSCC + VGGT  & 83.69            & 1.816          & 2.921           \\
		\rowcolor{gray!10}
		VGTT (Ours)           & \textbf{89.87}   & \textbf{1.252} & \textbf{2.014}  \\
		\midrule\midrule
		\multicolumn{4}{c}{RealEstate10K~\cite{zhou2018stereo} (SNR$\,=10$\,dB, out-of-domain)} \\
		\midrule
		Method                & AUC@$30^{\circ}$ & RRE            & RTE             \\
		\midrule
		DeepJSCC + VGGT  & 53.19            & 0.165          & 1.307           \\
		SwinJSCC + VGGT  & 70.49            & 0.080          & 0.634           \\
		\rowcolor{gray!10}
		VGTT (Ours)           & \textbf{78.09}   & \textbf{0.062} & \textbf{0.491}  \\
		\bottomrule
	\end{tabular}
\end{table}

\begin{table}[t]
	\centering
	\footnotesize
	\caption{Ablation analysis of VGTT modules on DTU with 8 input views. All variants are trained from scratch under identical settings. \checkmark and \ding{55} indicate whether each module is enabled; the gray row with all three modules enabled corresponds to the full VGTT configuration. The default LARA ablation uses a fixed allocation $\alpha\!=\!0.50$. The \worse{red} value in parentheses shows relative degradation vs. full VGTT.}		
	\label{tab:module_ablation}
	\setlength{\tabcolsep}{7pt}
	\begin{tabular}{ccc !{\vrule width 0.5pt} c c}
		\toprule
		LARA & DLCM & CLIS & AbsRel\,$\downarrow$ & RRE\,(°)\,$\downarrow$ \\
		\midrule
		\rowcolor{gray!10}
		\checkmark & \checkmark & \checkmark
		& \textbf{0.0206}\,($+$0\%) & \textbf{1.68}\,($+$0\%) \\
		\midrule
		\ding{55}  & \checkmark & \checkmark
		& 0.0209\,(\worse{$+$1.5\%}) & 1.96\,(\worse{$+$16.7\%}) \\
		\checkmark & \ding{55}  & \checkmark
		& 0.0225\,(\worse{$+$9.2\%}) & 4.62\,(\worse{$+$175\%}) \\
		\checkmark & \checkmark & \ding{55}
		& 0.0267\,(\worse{$+$29.6\%}) & 2.08\,(\worse{$+$23.8\%}) \\
		\checkmark & \ding{55}  & \ding{55}
		& 0.0296\,(\worse{$+$43.7\%}) & 5.43\,(\worse{$+$223\%}) \\
		\ding{55} & \ding{55}  & \ding{55}
		& 0.0305\,(\worse{$+$48.1\%}) & 6.48\,(\worse{$+$286\%}) \\
		\bottomrule
	\end{tabular}
\end{table}

\begin{figure*}[t]
	\centering
	\includegraphics[width=\textwidth]{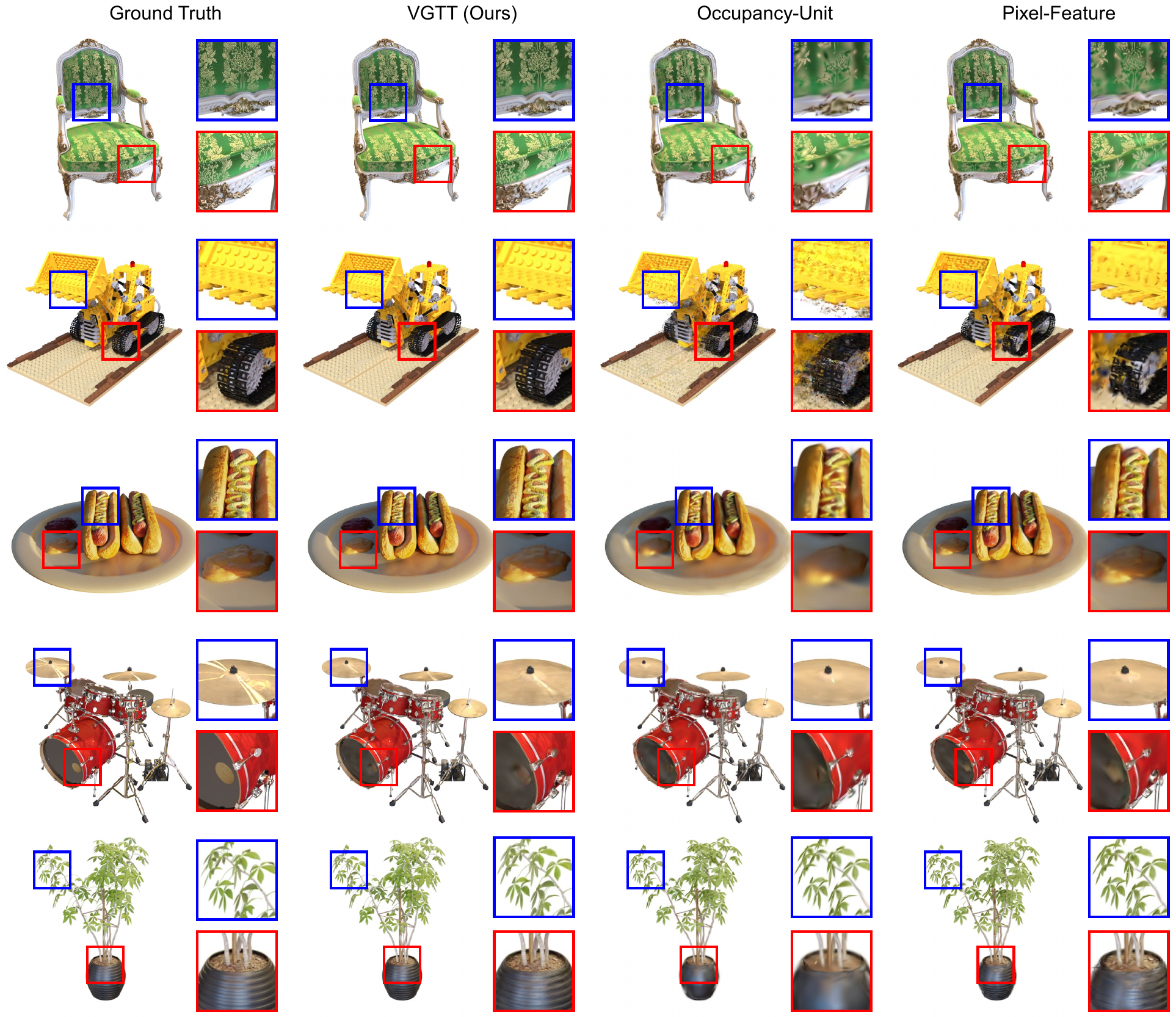}
	\caption{Qualitative comparisons of rendering results between occupancy-unit and pixel-feature baselines and our method on NeRF Synthetic~\cite{mildenhall2020nerf}. All methods are evaluated with 8 input views under a Rayleigh fading channel at SNR$\,=\!10$\,dB and CBR $\!=0.435$.}
	\label{fig:mvs-synthetic}
\end{figure*}

\begin{figure*}[t]
	\centering
	\includegraphics[width=\textwidth]{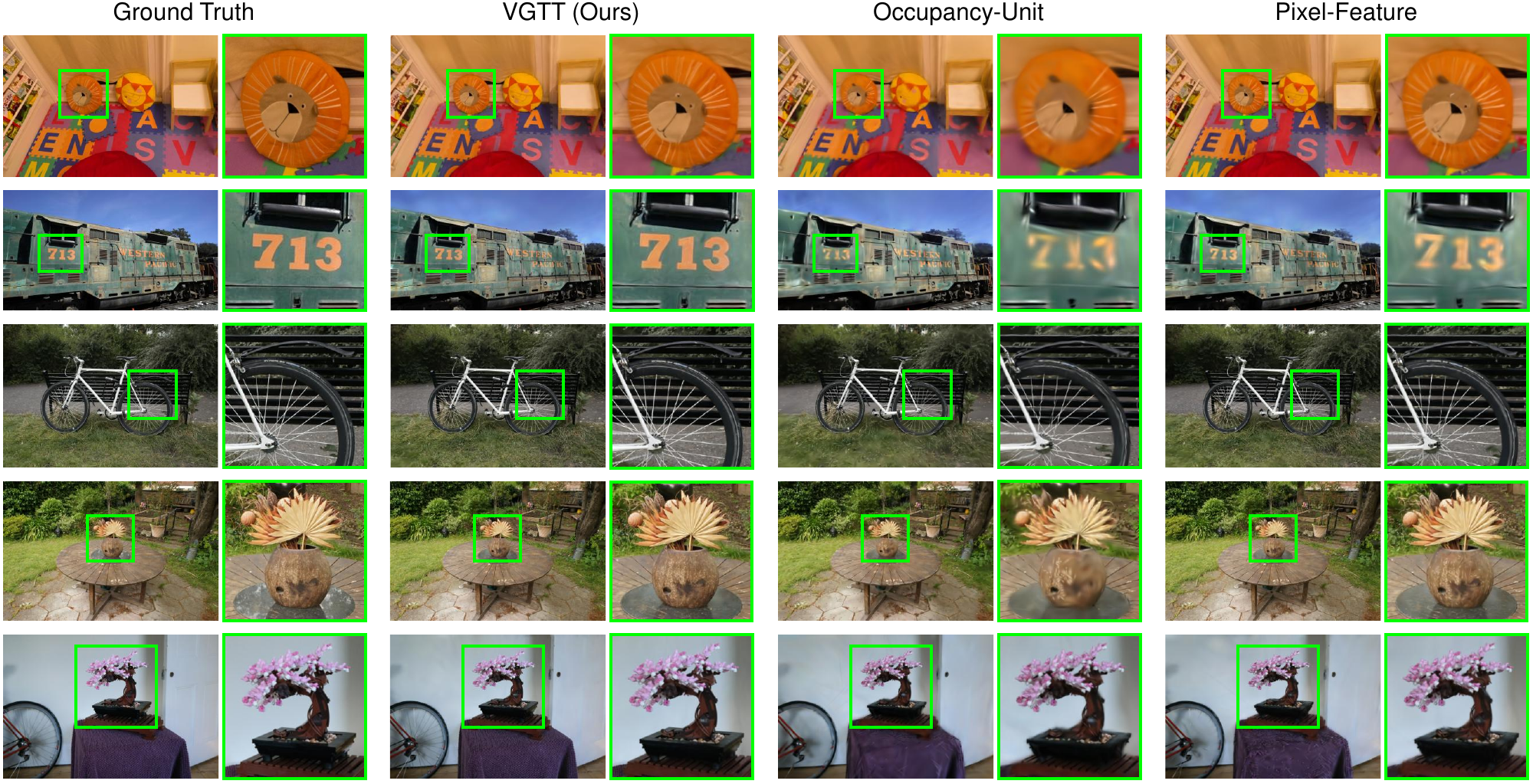}
	\caption{Qualitative comparisons of rendering results between occupancy-unit and pixel-feature baselines and our method on the real-world datasets Deep Blending~\cite{hedman2018deep}, Tanks\&Temples~\cite{knapitsch2017tanks}, and Mip-NeRF 360~\cite{barron2022mip}. All methods are evaluated with 8 input views under an AWGN channel at SNR$\,=\!10$\,dB and CBR $\!=0.435$.}
	\label{fig:mvs-real}
\end{figure*}

\textbf{Geometric fidelity.} Geometric fidelity is examined from three angles: point-map reconstruction, monocular depth estimation, and camera pose estimation. On DTU, Figure~\ref{fig:8-figs}\,\textbf{(b)} shows the Chamfer Distance of VGTT remaining the lowest from $4$ to $16$ views and growing only mildly from $13.32$\,mm to $14.05$\,mm, while competing pipelines rise more steeply. Figures~\ref{fig:8-figs}\,\textbf{(c)} and \textbf{(d)} report point accuracy and completeness at thresholds from $10$ to $50$\,mm, where VGTT achieves the best score at the stricter thresholds and remains competitive at the loosest $50$\,mm threshold\footnote{{\color{blue}Distances herein are measured in the normalized scale of VGGT and reported in nominal millimeters by taking one unit of this scale as one meter.}}. Table~\ref{tab:vgst_auc} extends point-cloud reconstruction to ScanNet++, ETH3D, and Tanks\&Temples, with VGTT achieving the highest AUC@$5/10$\,cm in every column by margins of $3$ to $5$ points over the strongest pixel-feature baseline. Table~\ref{tab:vgst_depth} reports zero-shot monocular depth on KITTI, NYU, and Sintel, with VGTT lowering AbsRel to $0.088$, $0.066$, and $0.501$ respectively and reaching the highest $\delta_{1}$ on all three datasets despite none being seen during training. Table~\ref{tab:vgst_pose} reports camera pose estimation on CO3Dv2, Mip-NeRF~360, and RealEstate10K under different channel and dataset conditions; VGTT improves AUC@$30^{\circ}$ over SwinJSCC by $7.14$, $6.18$, and $7.60$ points respectively while simultaneously lowering RRE and RTE. Beyond quantitative metrics, Figures~\ref{fig:mvs-synthetic} and \ref{fig:mvs-real} render visually sharper textures and more coherent shapes than the baselines deliver.

\textbf{Channel robustness.} Figures~\ref{fig:8-figs}\,\textbf{(f)} and \textbf{(h)} fix the CBR at $0.218$ and sweep the SNR from $-2$\,dB to $6$\,dB. VGTT keeps AbsRel near $4.2$--$4.5\%$ across the full range and AUC@$10^{\circ}$ between $39\%$ and $54\%$, with the worst SNR still above the strongest pixel-feature baseline. The SSCC baselines BPG+LDPC with $4$-QAM and $16$-QAM degrade abruptly once the SNR falls below the channel coding threshold, with AbsRel rising past the visible range and pose accuracy collapsing toward zero. The JSCC baselines SwinJSCC and DeepJSCC degrade more gracefully but still trail VGTT throughout the sweep. The contrast confirms that combining neural JSCC with the dual-level, channel-aware design of VGTT yields graceful degradation rather than the cliff effect characteristic of SSCC pipelines, which is the regime DTNs operate in under adverse wireless conditions~\cite{sheraz2024comprehensive}.

\textbf{Task versatility.} The geometric results above span multiple training-test gaps and task types, directly reflecting task versatility. Table~\ref{tab:vgst_auc} groups the 3D reconstruction evaluation into within-domain (ScanNet++ at SNR$\,=\!-2$\,dB), cross-domain (ETH3D at $4$\,dB), and out-of-domain (Tanks\&Temples at $10$\,dB) settings, and VGTT keeps a consistent lead across all three settings and all three view counts, showing that the transmitted representation is not tied to a specific dataset distribution. Tables~\ref{tab:vgst_depth} and \ref{tab:vgst_pose} extend the verification to zero-shot depth across three different domains and to pose estimation under three different channel and dataset conditions, where VGTT remains the best across all entries. The qualitative renderings in Figures~\ref{fig:mvs-synthetic} and \ref{fig:mvs-real} further confirm that the same transmitted payload, evaluated under Rayleigh fading on synthetic objects and AWGN on real-world scenes, supports diverse downstream rendering without per-task adaptation, with VGTT recovering the sharpest textures and the most coherent geometry across object and scene types.

\subsection{Ablation Studies}
\label{subsec:exp-ablation}

\textbf{Module ablation.} Table~\ref{tab:module_ablation} reports the module ablation on DTU {\color{blue}with $8$ input views} under an AWGN channel at SNR $\!=\!10$\,dB {\color{blue}and CBR $\!=0.435$. Removing LARA means that the budget is no longer split adaptively, and we replace it by the equal split $\alpha\!=\!0.5$, which keeps both anchors well represented and thus isolates the effect of adaptive allocation. This raises RRE by $16.7\%$ with a minor change in AbsRel ($+1.5\%$), as LARA assigns a larger share to the deep anchor, which carries the camera token, at this operating point. The benefit of adapting $\alpha$ across operating points is further examined in the rate allocation ablation below.} Removing DLCM raises RRE by $175\%$ but leaves AbsRel almost intact ($+9.2\%$){\color{blue}, so the channel-aware modulation matters most for the pose, whose prediction relies on a single camera token per view}. Removing CLIS {\color{blue}(replaced by direct copies of the recovered anchors)} shows another pattern, raising AbsRel by $29.6\%$ while affecting RRE much less ($+23.8\%$), since the missing auxiliary features primarily harm the dense geometry from the DPT Head. Removing both DLCM and CLIS further degrades both metrics, confirming that the two address orthogonal channel-side concerns. {\color{blue}Moreover, removing all three modules reduces VGTT to a conventional neural JSCC pipeline at the same split layers, and leads to the largest degradation, with AbsRel and RRE rising by $48.1\%$ and $286\%$, respectively. Overall, each module contributes to the geometry quality, and the degradation from removing all of them exceeds the sum of the three individual degradations on both metrics, which shows that the modules also complement each other.}

\begin{figure}[t]
	\centering
	\includegraphics[width=\columnwidth]{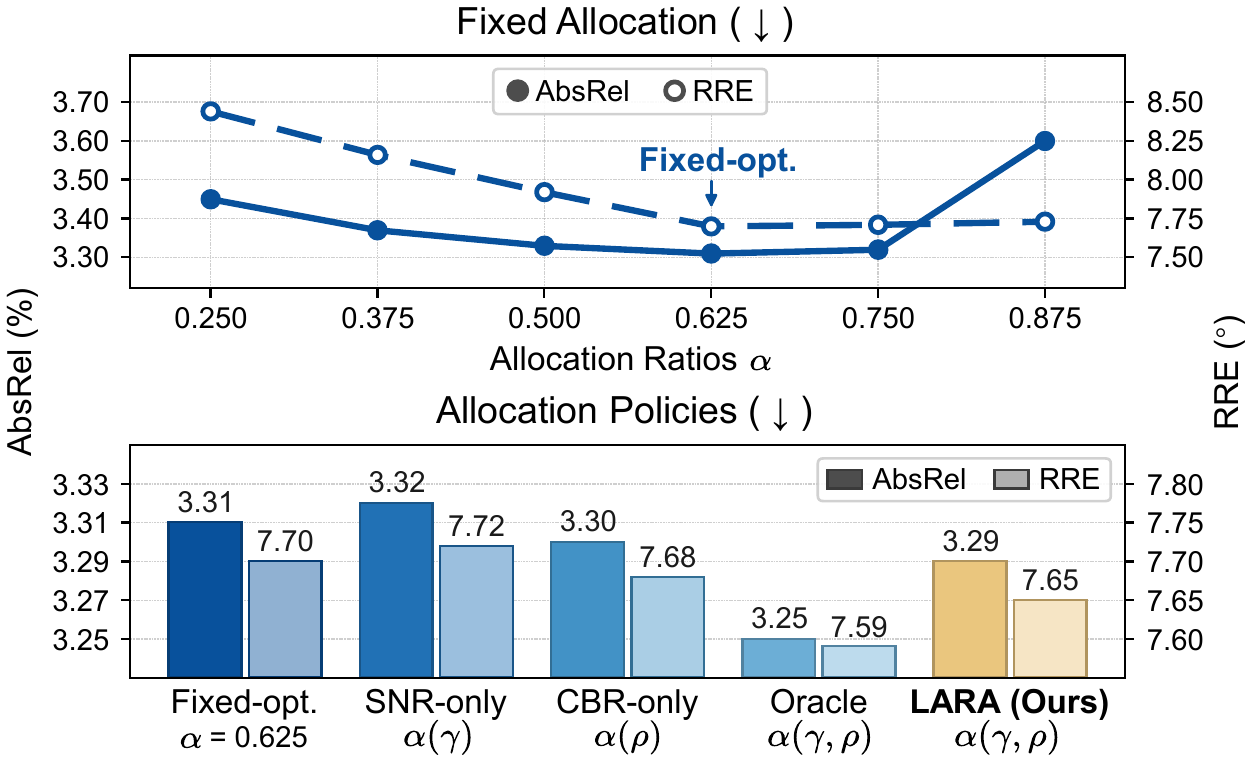}
	\caption{{\color{blue}Comparisons between rate allocation policies on DTU, with AbsRel and RRE averaged over 15 operating points. Top: the six fixed rate allocations. Bottom: the best fixed allocation (Fixed-opt.), the SNR-only, CBR-only, and oracle rate allocations, and LARA.}}
	\label{fig:lara_comp}
\end{figure}

\begin{figure}[t]
	\centering
	\includegraphics[width=\columnwidth]{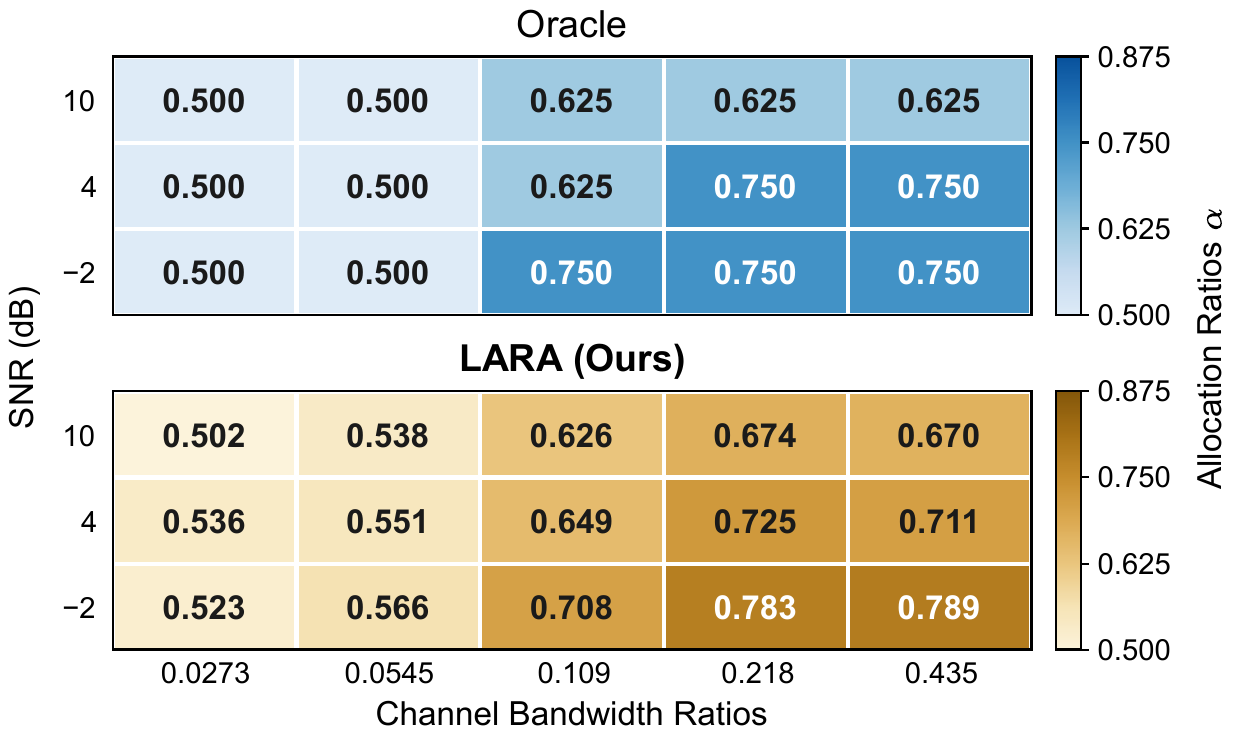}
	\caption{{\color{blue}Comparisons of allocation ratios $\alpha$ between the oracle and LARA on DTU. In general, both assign a larger share to the deep anchor as the CBR increases and as the SNR decreases, and LARA follows the oracle with a continuous output.}}
	\label{fig:lara_sweep}
\end{figure}

{\color{blue}\textbf{Rate allocation ablation.} To evaluate different rate allocation policies and verify that the adaptive allocation of LARA is effective, we extend the setting of Table~\ref{tab:module_ablation} from one single operating point to 15, namely $\gamma\in\{-2,4,10\}$\,dB and $\rho\in\{0.0273,0.0545,0.109,0.218,0.435\}$. All policies are evaluated with the same trained model. At each operating point, we evaluate the model with $\alpha$ fixed to each of the six multiples of $1/8$ in $[\alpha_{\min}, \alpha_{\max}]$, $\{0.25,0.375,0.5,0.625,0.75,0.875\}$, for which $\alpha D_\rho$ is an integer at all five CBRs.
	
Four rate allocation baselines are included:
\begin{itemize}
	\item \textbf{Fixed}: one $\alpha$ for all operating points. All six candidates are reported, and the one with the lowest validation loss averaged over the 15 points is marked as ``Fixed-opt.''
	\item \textbf{SNR-only},~\!$\alpha(\gamma)$: one $\alpha$ for each $\gamma$, selected by the validation loss averaged over the five values of $\rho$.
	\item \textbf{CBR-only},~\!$\alpha(\rho)$: one $\alpha$ for each $\rho$, selected by the validation loss averaged over the three values of $\gamma$.
	\item \textbf{Oracle},~$\alpha(\gamma,\rho)$: for each operating point, the candidate with the lowest loss on the test set, which is the upper bound for any allocation over these candidates.
\end{itemize}

Figure~\ref{fig:lara_comp} reports AbsRel and RRE averaged over all these operating points, from which three observations can be drawn. First, under a fixed allocation (top), a small $\alpha$ mainly hurts RRE, since the camera token resides in the deep anchor, while a large $\alpha$ mainly hurts AbsRel, since the shallow anchor carries the spatial details that the dense geometry relies on. A fixed $\alpha$ therefore has to balance the two, and the best compromise is $\alpha=0.625$. Second, the oracle still outperforms this best fixed allocation, which confirms the claim that the best split shifts with the channel state. Third, LARA achieves the lowest AbsRel and RRE among all policies except the oracle (bottom), and comes closest to this upper bound ($3.29\%$ and $7.65^{\circ}$ against $3.25\%$ and $7.59^{\circ}$), without any search over $\alpha$. The CBR-only allocation is closer to LARA than the SNR-only one, so the best $\alpha$ depends more on $\rho$ than on $\gamma$. Figure~\ref{fig:lara_sweep} shows where these differences come from. The oracle value changes mainly along the CBR axis. At the two lowest CBRs, the budget is small and is best shared equally at all SNRs. At higher CBRs, the additional symbols go to the deep anchor, and the more so as the SNR decreases, in line with the vulnerability of the camera token to channel noise. The output of LARA is continuous and in general moves between the candidate values taken by the oracle, indicating that LARA tracks the shift of the best rate allocation across operating points.}

{\color{blue}\textbf{Representation ablation.} In the baselines of Section~\ref{subsec:exp-result}, the transmitted object, the domain of the codec, and the training strategy all differ from VGTT at once, so the comparison there does not clearly isolate the benefit of transmitting geometry-aware semantic tokens. We therefore build a baseline named visual patch token transmission (VPTT). At the transmitter, each view passes through the DINOv2 tokenizer only, and the resulting patch tokens are encoded by a SwinJSCC encoder~\cite{yang2024swinjscc} and sent through the channel. At the receiver, a SwinJSCC decoder recovers the patch tokens of each view, the camera and register tokens are appended to them, and the full AA backbone then performs the cross-view reasoning before the prediction heads output the 3D attributes. Compared with VGTT, VPTT moves the AA backbone from the transmitter to the receiver, so that the channel carries per-view patch tokens instead of geometry tokens. Like VGTT, VPTT is optimized end-to-end with the wireless channel in the loop.
	
Table~\ref{tab:rep_ablation} reports the results, which exhibit two patterns. First, VGTT is better at all CBRs on point clouds and at all but the lowest CBR on depth maps, where the two are nearly tied, and the gap widens as the CBR grows, \eg the gain in point-cloud accuracy grows from $6.5$ points at CBR$\,=\,0.0273$ to about $11$ points at CBR$\,\geq\,0.109$. In VPTT, the cross-view reasoning is performed at the receiver on channel-distorted patch tokens, and the residual distortion propagates through all AA blocks into the recovered geometry. In VGTT, the cross-view reasoning is completed at the transmitter on the clean input, so the additional symbols at higher CBRs directly improve the fidelity of the geometry tokens. Second, on camera poses, the two schemes cross over between CBR$\,=\,0.109$ and $0.218$. VPTT is better at low CBRs because its camera tokens are not transmitted and the pose is inferred from the recovered patch tokens of all views, whereas the camera token of VGTT receives too few symbols at these CBRs. Once the CBR reaches $0.218$, the transmitted camera token becomes reliable and VGTT takes the lead. Moreover, running the AA backbone at the receiver also costs latency: at 8 views, the receiver of VPTT takes $1.97$\,s, while that of VGTT takes $0.36$\,s as it runs the prediction heads only. Overall, geometry tokens give better point-cloud and depth quality, better pose accuracy once the CBR is sufficient for the camera token, and a much lighter receiver as immersive services favor, which supports the choice of the transmitted representation in VGTT.}

\begin{table}[t]
	\centering
	\footnotesize
	\caption{Ablation analysis of VGTT representations on DTU with 8 input views. \textcolor[HTML]{003399}{VPTT} (visual patch token transmission) transmits the \emph{patch tokens} output by the DINOv2 tokenizer and runs the AA backbone at the receiver, whereas \textcolor[HTML]{8B0012}{VGTT} transmits the \emph{geometry tokens} produced by both the DINOv2 tokenizer and the AA backbone. Patch tokens are per-view image tokens and fall into the pixel-feature category, so VPTT encodes and transmits them with the SwinJSCC backbone. Both VPTT and VGTT are evaluated using the same channel conditions. We report point-cloud accuracy Acc.\ at the 20\,mm threshold (\%, $\uparrow$), depth-map AbsRel ($\downarrow$), camera-pose AUC@10$^\circ$ (\%, $\uparrow$), and receiver latency (sec, $\downarrow$). Better results per CBR are in \textbf{bold}.}
	\label{tab:rep_ablation}
	\setlength{\tabcolsep}{5.4pt}
	\begin{tabular}{c ccc ccc}
		\toprule
		\multirow{2.5}{*}{CBR $\rho$} & \multicolumn{3}{c}{VPTT} & \multicolumn{3}{c}{VGTT (Ours)} \\
		\cmidrule(lr){2-4}\cmidrule(lr){5-7}
		& Acc.\,$\uparrow$ & AbsRel\,$\downarrow$ & AUC\,$\uparrow$ & Acc.\,$\uparrow$ & AbsRel\,$\downarrow$ & AUC\,$\uparrow$ \\
		\midrule
		0.0273 & 37.73 & \textbf{0.0526} & \textbf{16.00} & \textbf{44.25} & 0.0537 & 5.49 \\
		0.0545 & 44.89 & 0.0408 & \textbf{20.39} & \textbf{54.01} & \textbf{0.0364} & 8.66 \\
		0.1090  & 52.20 & 0.0285 & \textbf{31.85} & \textbf{63.32} & \textbf{0.0263} & 21.44 \\
		0.2180  & 57.86 & 0.0259 & 53.47 & \textbf{69.08} & \textbf{0.0230} & \textbf{55.20} \\
		0.4350  & 62.34 & 0.0238 & 85.81 & \textbf{73.22} & \textbf{0.0206} & \textbf{94.33} \\
		\midrule
		Latency\,$\downarrow$ & \multicolumn{3}{c}{1.97} & \multicolumn{3}{c}{0.36} \\
		\bottomrule
	\end{tabular}
\end{table}

\begin{figure}[t]
	\centering
	\includegraphics[width=\columnwidth]{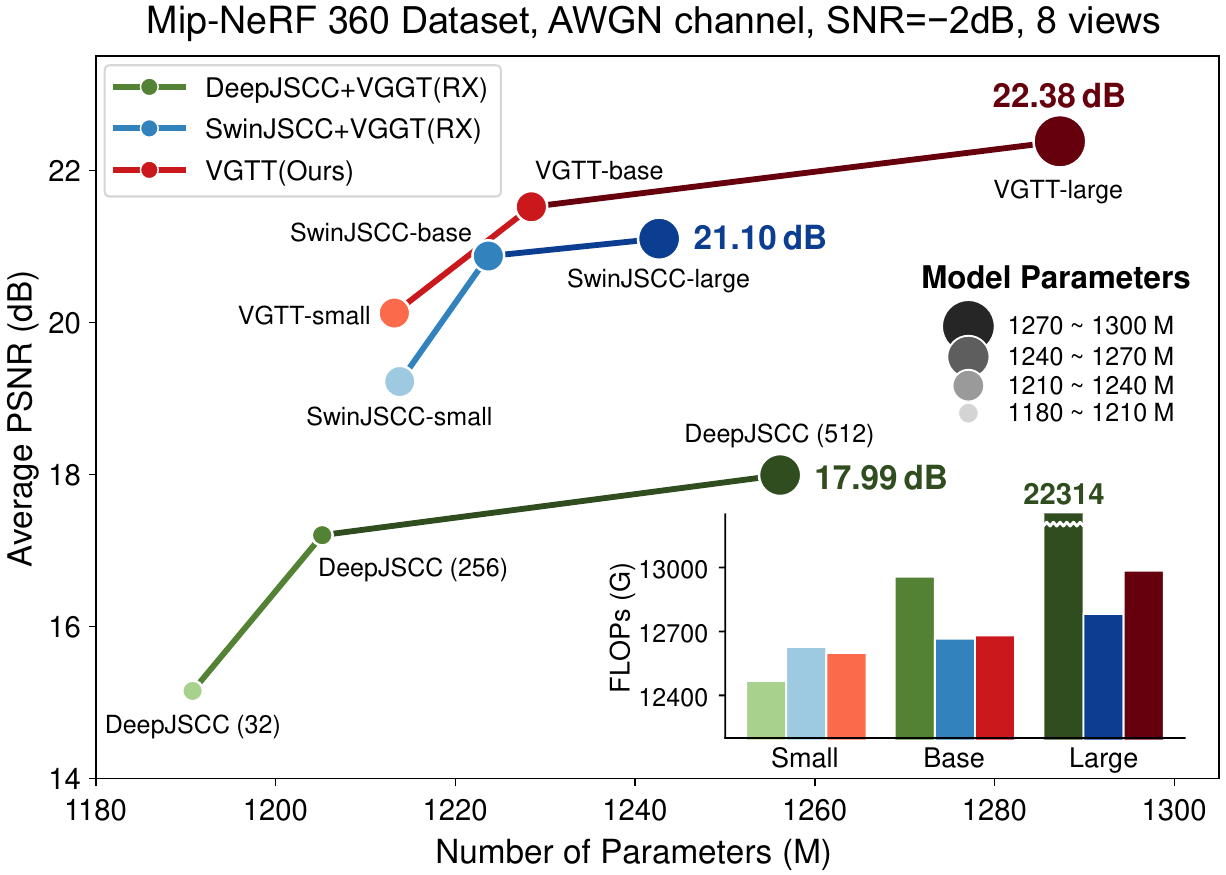}
	\caption{Comparisons between pixel-feature baselines and our method scaling with model size on Mip-NeRF~360. Baseline configurations follow~\cite{yang2024swinjscc}. VGTT scales more favorably than the baselines, achieving a better quality-quantity trade-off.}
	\label{fig:vgst_scaling}
\end{figure}

\textbf{Model size ablation.} Figure~\ref{fig:vgst_scaling} compares three VGTT variants (VGTT-small, VGTT-base, VGTT-large with JSCC-encoder bottleneck dimensions $D\!=\!128, 256, 512$) against pixel-feature baselines on Mip-NeRF~360 under AWGN at SNR$\,=\!-2$\,dB. VGTT scales smoothly with model size, with PSNR rising from $20.12$\,dB to $21.52$\,dB and then to $22.38$\,dB as $D$ grows. At comparable sizes, VGTT-large gains $+1.28$ and $+4.39$\,dB over SwinJSCC-large and DeepJSCC-large respectively, and VGTT-base already exceeds the strongest baseline at any size, indicating that the gain comes from the representation and channel-aware design rather than the scale.

\begin{figure}[t]
	\centering
	\includegraphics[width=\columnwidth]{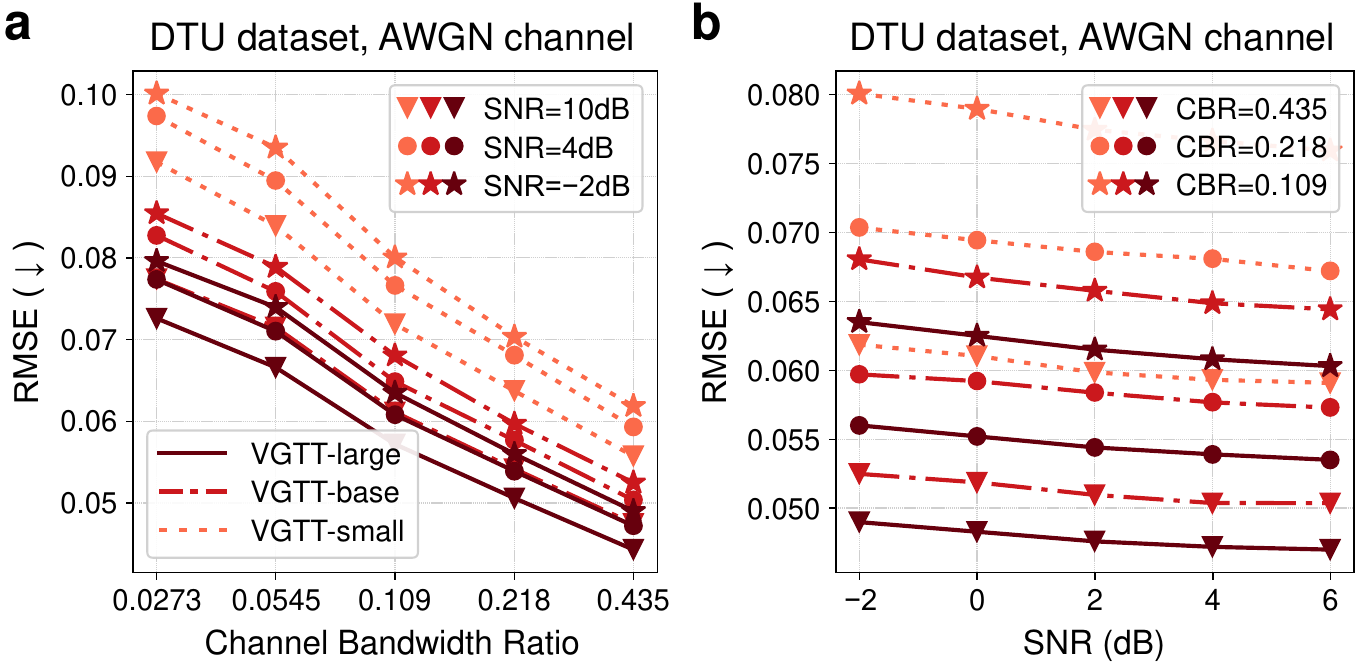}
	\caption{Ablation analysis of VGTT variants under varying CBR and SNR conditions on DTU. At each bandwidth setting, we use the same fraction of the bottleneck budget for all three variants and report the CBR of VGTT-large (\eg $0.435$ denotes the full budget for each variant). The ablation confirms that VGTT remains robust under bandwidth and channel conditions beyond its training coverage.}
	\label{fig:vgst_rmse}
\end{figure}

\textbf{Channel condition ablation.} Figure~\ref{fig:vgst_rmse} sweeps the CBR and SNR with the three VGTT variants on DTU under AWGN. Two regularities stand out. First, the RMSE drops considerably as the CBR grows but moves only slightly as the SNR grows, so VGTT is a bandwidth-driven rather than channel-sensitive system. Second, the three variants share the same curve shape with a steady vertical gap, so VGTT's response to channel conditions does not depend on model size. Even at SNR$\,=\!-2$\,dB and CBR$\,=\!0.0273$, both well outside the training operating ranges, the RMSE stays at a usable level, confirming robustness beyond the training coverage.

\section{Conclusion}
\label{sec:conclusion}
We propose Visual Geometry Token Transmission (VGTT), a new wireless 3D delivery paradigm that unifies representation and transmission through geometry-aware semantic tokens, addressing their decoupling in existing methods. VGTT treats geometric semantics and spatial details as two complementary levels and integrates three channel-aware components, LARA, DLCM, and CLIS, built upon an asymmetric neural JSCC codec end-to-end. Experiments confirm that VGTT achieves the bandwidth-latency-fidelity trade-off while maintaining channel robustness and task versatility, offering a scalable foundation for closed-loop DTNs in 6G immersive communication.

\textbf{Limitations and future work.} Three directions remain open. First, the inherited VGGT backbone has computation that grows with the number of input views and tokens per view, {\color{blue}which adds to the end-to-end latency at the transmitter and would limit deployment in uplink scenarios where the transmitter is itself a resource-constrained edge device}; a lightweight backbone is a natural next step. Second, VGTT only processes a fixed set of views in one batch and does not yet handle the continuous view streams common in embodied robotics and autonomous driving; extending VGTT to streaming is a logical follow-up. Third, constrained by space, the current evaluation only covers AWGN and Rayleigh fading channels in simulation; more comprehensive tests under complex channel impairments and broader system environments are left to future work.
\bibliographystyle{IEEEbib}
\bibliography{ref}

\end{document}